%% file: sprint.tex
\documentclass{article}

\usepackage[margin=1in]{geometry}

\usepackage[round]{natbib}

\usepackage{url}

\usepackage{hyperref} 

\usepackage{amsmath}
\allowdisplaybreaks
\usepackage{amsthm}
\usepackage{xspace}
\usepackage{amsfonts}
\usepackage{stmaryrd}

\usepackage{graphicx}
\usepackage{subfig}

\usepackage{booktabs}
\usepackage{multirow}

\usepackage{algorithm}
\usepackage[noend]{algpseudocode}

\usepackage[table]{xcolor}
\definecolor{txtgreen}{RGB}{0,120,80}
\definecolor{txtred}{RGB}{180,50,50}

\usepackage{enumitem}

\usepackage[T1]{fontenc}

\theoremstyle{plain}
\newtheorem{theorem}{Theorem}[section]

\theoremstyle{definition}
\newtheorem{definition}[theorem]{Definition}

\theoremstyle{remark}

\makeatletter
\usepackage{tikz}
\usetikzlibrary{calc}
\newcommand*{\circled}[2][]{\tikz[baseline=(C.base)]{
    \node[inner sep=0pt] (C) {\vphantom{1g}#2};
    \node[draw, circle, inner sep=0.5pt, yshift=1pt] 
        at (C.center) {\vphantom{1g}};}}
\makeatother

\newcommand{\Tiptoe}{\textsc{Tiptoe}\xspace}
\newcommand{\Pacmann}{\textsc{Pacmann}\xspace}
\newcommand{\SPRINT}{\textsc{Sprint}\xspace}

\newlength{\figwidth}
\title{\SPRINT: Scalable Private Retrieval with Indexed Neighbor Trees}
\author{
	Xuefeng Xu\\
	University of Warwick\\
	\texttt{\normalsize xuefeng.xu@warwick.ac.uk}
	\and
	Graham Cormode\\
	University of Oxford\\
	\texttt{\normalsize graham.cormode@cs.ox.ac.uk}
  \and
	Hakan Ferhatosmanoglu\\
	University of Warwick\\
	\texttt{\normalsize hakan.f@warwick.ac.uk}
}

\begin{document}

\maketitle

\begin{abstract}
Vector search is a core operation in systems for recommendation and retrieval-augmented generation, but query embeddings can reveal sensitive information. Private vector search must hide not only the query itself but also the data-dependent search path, while keeping retrieval accurate and affordable at scale.
Existing private vector search methods either incur high server-side computation, require many rounds of client-server interaction, or suffer from poor retrieval quality.
We present \SPRINT, a private-search framework that treats search as a sequence of fixed-size retrieval steps: the server privately returns candidates, while the client scores them and chooses what to explore next. This separation lets the client make query-dependent search decisions without exposing them to the server.
\SPRINT realizes this design with a balanced hierarchy whose levels can be retrieved independently using private information retrieval (PIR), with sibling vectors packed to reduce PIR work.
The hierarchy supports progressive results and a tunable logarithmic number of rounds, while total server-side computation is sublinear in the database size, without an additional multiplicative dependence on the number of rounds. 
\SPRINT also shares retrieved candidates across a batch of queries, reducing amortized server computation.
Experiments on real-world datasets show significantly improved accuracy-efficiency trade-offs over existing methods and substantial benefits from batched query processing.
\end{abstract}

\section{Introduction}
\label{sec:intro}
Privacy-preserving similarity search over large vector databases is increasingly important in applications such as recommendation systems~\cite{Sarwat2017} and retrieval-augmented generation (RAG)~\cite{Zhao2024}. A client issues a query vector and seeks to retrieve the top-$k$ most similar vectors, measured by metrics such as inner product or Euclidean distance, from a public database hosted on an untrusted server.
Since the query vector may encode sensitive information about the user, it is essential to perform retrieval without revealing any information about the query. The large database size and high dimensionality of modern vector databases make private retrieval computationally expensive. 

Beyond efficient top-$k$ retrieval, vector database management systems (VDBMSs) must support diverse query workloads, including batched queries and multi-vector searches \cite{Pan2024}. Existing systems such as Milvus~\cite{Wang2021} exploit commonalities across queries to speed up processing the batch.
Prior private methods batch candidate retrievals within one query, but do not share candidates across distinct queries~\cite{Henzinger2023,Zhou2025}. Practical private search should capture cross-query reuse while balancing retrieval quality, latency, and server computation, and support progressive results and use of application-specific scoring functions.

\Tiptoe~\cite{Henzinger2023} builds on SimplePIR~\cite{Henzinger2023a}, which uses linearly homomorphic encryption~\cite{Paillier1999} for secure inner product computations on the server side.
It employs an Inverted File (IVF) index~\cite{Ferhatosmanoglu2001, Zobel2006}, clustering the database into $O(\sqrt{N})$ clusters and caching the cluster centroids on the client side. 
The client selects the nearest centroid and uses an encrypted query to retrieve distances to its vectors. It then sorts them and uses a second PIR query to retrieve the top-$k$ results. The communication cost is $O(\sqrt{N})$, where $N$ is the number of vectors in the database. The retrieval quality is often poor, with 10-Recall@10 often below $0.4$. The server-side computation is $O(N)$ and scales linearly with the number of clusters searched, resulting in prohibitively high computational cost. The client must wait for the entire server-side computation to complete before receiving results, leading to high latency.
Very recent work, Amora~\cite{Wang2026}, also builds on SimplePIR~\cite{Henzinger2023a} and focuses on improving the communication cost. However, the computation cost on the server side remains $O(N)$.

\Pacmann~\cite{Zhou2025} adopts PianoPIR~\cite{Zhou2024}, a cryptographic method that securely retrieves an item from a public database without revealing which item is retrieved.
The index structure builds on NGT~\cite{Iwasaki2018}, a graph-based method. The client first examines locally cached vectors to identify initial nodes, then iteratively retrieves neighboring nodes, and determines the next node to query. Since similarity computations are performed on the client side, server latency is reduced compared to \Tiptoe. However, this approach requires many rounds of interaction between the client and server, and the total server-side computation scales linearly with the number of rounds.
Without preprocessing, any linear scan PIR implementation incurs  server-side computation cost  $\Theta(hbN)$, where $h$ is the number of graph hops and $b$ is the number of neighbors per node. Since the lower bound of server-side computation is $\Omega(N)$, each hop (round) requires a scan over the entire database, which is prohibitively expensive for large databases.
With preprocessing-based PIR and batching, the server-side computation can be reduced to $\tilde{O}(h\sqrt{bN})$, but still scales linearly with the number of interaction rounds.
The number of rounds is typically several dozen, which limits the approach's practicality in real-world deployments.
\begin{figure}[t]
\centering%
\includegraphics[width=0.7\columnwidth]{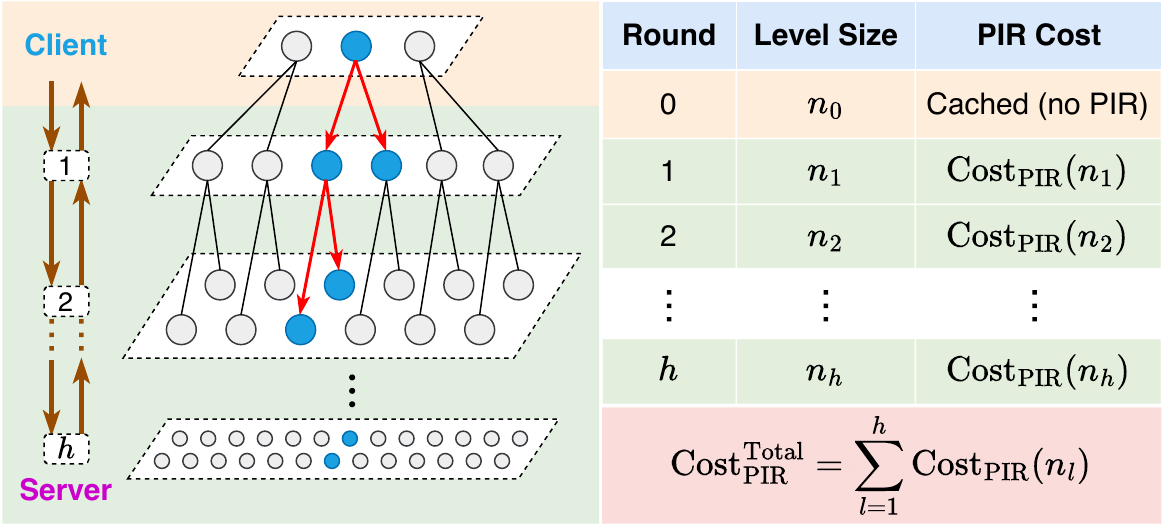}%
\caption{Hierarchical tree index used in \SPRINT.}%
\label{fig:hier-tree}%
\end{figure}
\begin{table*}[t]
\caption{Comparison of private vector search methods.}
\label{tab:compare}
\centering
\begin{tabular}{cccc}
	\toprule
	Aspect & \Tiptoe & \Pacmann & \SPRINT (Ours) \\
	\midrule
  Index structure & Flat IVF & Proximity graph & Balanced hierarchical tree \\
  Client caching & Centroids of clusters & Real vectors & Real vectors \\
  Interaction rounds & 2 & Multiple (12--20) & $O(\log_b N)$ (tunable) \\
  Progressive results & No & Yes & Yes \\
  Distance computation side & Server & Client & Client \\
  Server computation cost & $O(N)$ & $\tilde{O}(h\sqrt{bN})$ & $\tilde{O}(\sqrt{bN})$ \\
  Retrieval accuracy & Low & High & High \\
  Retrieval latency & High & Medium & Low \\
	\bottomrule
\end{tabular}
\end{table*}

To address these challenges, we design \SPRINT around three key principles. 
\circled{1} \emph{Accuracy and efficiency}: Achieving high retrieval accuracy while minimizing server-side computation is crucial. The total server-side computation across all search rounds should be sublinear in the database size, without an additional multiplicative dependence on the number of rounds. This is to scale the total server-side computation with the database size, which is the dominant factor.
\circled{2} \emph{Progressive results}: Allowing clients to obtain valid intermediate results while maintaining query-independent access patterns. A single heavy retrieval round can incur high latency, while multiple rounds of progressive interaction can provide low-latency intermediate results. Again, the total server-side computation should remain independent of the number of rounds.
\circled{3} \emph{Diverse query workloads}: Supporting application-specific scoring functions and processing multiple queries. Clients may require different functions to select the retrieved candidates. Moreover, clients may issue multiple queries, and the search procedure should process them together efficiently.

For \circled{1} \emph{Accuracy and efficiency}, we design a balanced hierarchical tree index that organizes the database into a level-by-level structure. As illustrated in Figure~\ref{fig:hier-tree}, each node corresponds to a vector, and the tree is constructed such that every parent at a given level has the same number of children. 
The client retrieves a fixed number of candidate vectors per level using PIR, scores them locally, and selects candidates for the next level. Sibling vectors are packed into fixed-size groups to reduce PIR work, and top-level vectors are cached to initialize search locally.
The number of rounds $h$ (the height of the tree) is logarithmic in the database size $N$ and can be tuned via the branching factor $b$ and the number of cached top-level nodes $n_0$. More precisely, $h \approx \lceil \log_b (N/n_0) \rceil$. The total server-side computation across all rounds is the sum of the PIR computation cost at each level $\sum_{l=1}^h \text{Cost}_\text{PIR}(n_l)$, where $n_l$ is the number of nodes at level $l$. With preprocessing-based PIR and batching, the total server-side computation is $\tilde{O}(\sqrt{bN})$, which is sublinear in the database size and does not incur a multiplicative factor of the number of rounds. As confirmed empirically in Section~\ref{sec:expt}, \SPRINT achieves high accuracy and low latency while guaranteeing query privacy.

For \circled{2} \emph{Progressive results}, the hierarchical structure allows the client to get intermediate results at each level with low latency, which are always valid database vectors. Caching additional upper levels on the client side further reduces latency and improves accuracy by performing more computation locally before querying the server. Importantly, the server-side computation remains independent of the number of rounds, as the total server-side computation is $\tilde{O}(\sqrt{bN})$. We minimize this server-side computation by tuning the branching factor $b$ in Section~\ref{sec:cost-analysis} using the analysis to guide its selection.
By the security guarantees of PIR and balanced tree structure, the server observes fixed-size retrievals at each level, avoiding leakage from variable retrieval lengths. Therefore, the server learns nothing about which indices are accessed at each level and gains no information about the query vector or the search path. 

For \circled{3} \emph{Diverse query workloads}, the client retrieves candidate vectors using PIR and performs similarity computations locally, allowing the use of application-specific scoring functions to select candidates for the next level. 
In contrast, \Tiptoe performs distance computation on the server over encrypted queries, thus supporting application-specific scores, or shared retrieval across a batch, requires additional secure computation.
An important capability of \SPRINT is efficient batch query processing. Rather than performing independent private searches for multiple query vectors, \SPRINT allows them to share candidate retrievals and amortize PIR computation across the batch. This is particularly useful for workloads involving multiple related queries. We develop a batched search algorithm that maintains query-specific results while sharing the retrieval process, and demonstrate substantial reductions in amortized server-side computation. For example, on UKBench, batching 10 queries reduces the server computation time required to achieve 0.9 recall from approximately 0.84 ms to 0.17 ms per query.

Table~\ref{tab:compare} summarizes the comparison between \SPRINT and prior work. Compared to \Tiptoe, \SPRINT achieves server-side computation sublinear in the database size, moves distance computations to the client side with reduced latency, enables progressive results, and caches real vectors rather than centroids, which further improves retrieval accuracy. Compared to \Pacmann, \SPRINT provides tunable interaction rounds with logarithmic dependence on the database size, rather than a fixed large number of iterations. Its balanced hierarchical tree packs sibling nodes into fixed-size groups for PIR retrieval, while keeping the total server-side computation at $\tilde{O}(\sqrt{bN})$ without a multiplicative factor for the number of rounds $h$. As confirmed in the experiments, \SPRINT achieves a better accuracy-efficiency trade-off with guaranteed query privacy.

Our contributions are summarized as follows:
\begin{enumerate}[leftmargin=*]
\item We propose \SPRINT, a flexible private vector search framework that supports tunable interaction rounds, client-side caching, and progressive search under query-independent access patterns (Section~\ref{sec:priv-protocol}).
\item We design a balanced hierarchical tree index tailored to private retrieval and pack sibling nodes into fixed-size groups for efficient PIR retrieval, enabling efficient candidate exploration while preserving query privacy (Section~\ref{sec:hier-tree}).
\item We show that the total server-side computation is $\tilde{O}(\sqrt{bN})$ under preprocessing-based PIR, without an additional multiplicative factor for the number of interaction rounds, and analyze PIR-aware index parameterization (Section~\ref{sec:cost-analysis}).
\item We develop a batch query processing method that shares candidate retrievals across multiple queries, extending individual processing to batch workloads and reducing amortized server-side computation (Section~\ref{sec:batch-query}).
\item We evaluate \SPRINT on real-world datasets, demonstrating significant improvements in accuracy-efficiency trade-offs against existing methods and further benefits from batch query processing (Section~\ref{sec:expt}).
\end{enumerate}
\section{Related Work}
\label{sec:related-work}
\begin{table}[t]
\caption{Privacy settings for vector search.}
\label{tab:privacy-settings}
\centering
\begin{tabular}{ccc}
	\toprule
	Database & Query & Typical Technique \\
	\midrule
  \rowcolor{yellow} \textcolor{txtgreen}{Public} & \textcolor{txtred}{Private} & Private Information Retrieval \\
  \textcolor{txtred}{Private} & \textcolor{txtgreen}{Public} & Searchable Encryption \\
  \textcolor{txtred}{Private} & \textcolor{txtred}{Private} & Oblivious RAM \\
  \textcolor{txtgreen}{Public} & \textcolor{txtgreen}{Public} & Plaintext Search \\
	\bottomrule
\end{tabular}
\end{table}
Private vector search can be categorized according to the privacy requirements of the database and the query, as summarized in Table~\ref{tab:privacy-settings}. When both the database and the query are public, the problem reduces to standard plaintext vector search. The remaining settings involve different privacy requirements and security mechanisms.

The first setting, where the database is public but the query is private, is the focus of this work. Since the database is public, clients could perform search locally, but maintaining a complete copy is impractical for large databases and resource-constrained clients. Alternatively, Trusted Execution Environments (TEEs)~\cite{Sabt2015} could support efficient search, but require trust in the hardware and software implementation. Homomorphic Encryption (HE)~\cite{Paillier1999} enables computation over encrypted queries, such as \Tiptoe~\cite{Henzinger2023}, but directly evaluating similarities and selecting candidates can incur substantial server-side computation. Instead, Private Information Retrieval (PIR) allows clients to retrieve vectors without revealing their access patterns. Recent works such as \Pacmann~\cite{Zhou2025}, as well as our approach \SPRINT operates in this setting. 
Other paradigms, such as Secure Multi-Party Computation (MPC)~\cite{Yao1982}, introduce additional parties and trust assumptions, while Differential Privacy (DP)~\cite{Dwork2014} addresses a different privacy objective. These models fall outside our scope.

The second setting assumes a private database and a public query, and is commonly addressed using Searchable Encryption (SE) techniques~\cite{Wang2016,Wang2022}. In this scenario, a data owner encrypts the database before outsourcing it to an untrusted server, while authorized clients are allowed to search over the encrypted data. The primary goal is to protect the confidentiality of the database rather than the query. Consequently, the techniques employed are different from those used in PIR-based systems and typically rely on symmetric or asymmetric searchable encryption schemes.

The third setting assumes that both the database and the query are private. Such settings have been studied using Oblivious RAM (ORAM) and other cryptographic techniques~\cite{Chen2020,Zhu2025,Liu2025}. These works differ in database ownership: Chen et al.~\cite{Chen2020} consider server-owned private data, Zhu et al.~\cite{Zhu2025} study client-outsourced data, and Liu et al.~\cite{Liu2025} consider third-party data ownership. ORAM can also hide access patterns during vector search, but its client-state management and coordination requirements can complicate deployment with multiple independent clients.
\section{Preliminaries}
\label{sec:preliminary}
\subsection{Approximate Nearest Neighbor Search}
\label{sec:ann}
Approximate Nearest Neighbor (ANN) search aims to efficiently retrieve vectors from a large database that are most similar to a given query vector. Unlike exact NN search, which demands finding the true closest vectors, ANN relaxes this requirement and returns approximate results in exchange for significantly improved efficiency. This trade-off is particularly useful in high-dimensional settings, where exact search is computationally expensive.

\smallskip
\noindent
\textbf{Indexing methods.}
To accelerate search, ANN systems typically rely on index structures that narrow the search space to a small set of candidate vectors. These methods often partition the vector space or construct graph-based structures to enable fast traversal. Representative approaches include clustering and Inverted File (IVF) indices~\cite{Zobel2006, Ferhatosmanoglu2001}, hierarchical variants such as SPANN~\cite{Chen2021}, and graph-based methods including NGT~\cite{Iwasaki2018} and HNSW~\cite{Malkov2020}. A widely used library of ANN algorithms is FAISS~\cite{Douze2024}.

\smallskip
\noindent
\textbf{Distance measures.}
Vector similarity is quantified using a distance measure. Common choices include inner product, cosine similarity, and Euclidean distance. In this work, we focus on \textbf{inner product}, which is widely used in applications such as recommendation systems and information retrieval. Our approach can be extended to other metrics: cosine similarity can be reduced to inner product by normalizing vectors to unit length, and Euclidean distance can be handled via standard preprocessing techniques \cite[Table~2]{Douze2024}.

\smallskip
\noindent
\textbf{Accuracy metrics.}
We evaluate ANN performance using the widely adopted $c$-Recall@$k$ metric. Let $R$ denote the set of $c$ ground-truth nearest neighbors and $\hat{R}$ the set of $k$ retrieved results. The metric is defined as $c$-Recall@$k=|R \cap \hat{R}|/|R|$. For example, 10-Recall@10, used in ANN-Benchmarks \cite{Aumueller2020}, measures the fraction of the true top-10 nearest neighbors that appear in the retrieved top-10 results.
\subsection{Private Information Retrieval}
\label{sec:pir}
Private Information Retrieval (PIR) \cite{Chor1998} allows a client to retrieve an item from a public database hosted by an untrusted server without revealing which item is being accessed. PIR ensures query privacy while still enabling correct data retrieval. Many PIR schemes are based on cryptographic primitives such as homomorphic encryption \cite{Gentry2009}. Concretely, let $V = (V_1, \dots, V_N)$ be database vectors of $N$ items, and let $i \in [N]$ denote the index of the item requested by the client. The client encodes $i$ as a one-hot vector, encrypts it as $\llbracket \text{one-hot}(i) \rrbracket$, and sends the encrypted query to the server. The server computes the dot product between the encrypted query and the database, obtaining an encrypted response $\llbracket V_i \rrbracket$, which is returned to the client and decrypted to recover $V_i$.

PIR schemes inherently involve trade-offs among computation and communication (server-side and client-side). Reducing communication typically increases computation, and vice versa; similarly, lowering the client's workload often shifts additional cost to the server. Classical results show that, without preprocessing, any PIR protocol requires $\Omega(N)$ server-side computation~\cite{Beimel2004}, since the server must process all database items to avoid leaking information about the queried index. Recent work has explored preprocessing-based PIR schemes that improve efficiency. SimplePIR~\cite{Henzinger2023a} uses linearly homomorphic encryption to achieve $O(N)$ server-side computation while reducing communication to $O(\sqrt{N})$. PianoPIR~\cite{Zhou2024} further leverages one-way functions to achieve both $\tilde{O}(\sqrt{N})$ server-side computation and communication.
\section{Private Vector Search}
\label{sec:private-search}
\begin{table}[t]
\caption{Notation.}
\label{tab:notation}
\centering
\begin{tabular}{cc}
	\toprule
	Symbol & Meaning \\
	\midrule
  $q$   & Query vector \\
  $V$   & Database vectors \\
  $k$   & Number of nearest neighbors \\
  $d$   & Dimension of vectors \\
	$N$   & Number of database vectors \\
	$n_l$ & Number of nodes at level $l$ \\
	$b_l$ & Tree branching factor at level $l$ \\
	$h$   & Height of the tree \\
	$w$   & Beam width for search \\
  $m$   & Batch size for a group of queries \\
	\bottomrule
\end{tabular}
\end{table}
In this section, we first describe the system model and privacy goals. We then present the design of our PIR-based private vector search protocol and vectors packing approach. We discuss the structural requirements imposed by privacy and present a hierarchical indexing method designed to satisfy these requirements. We analyze the server-side computation cost of our approach and compare it with prior work. Finally, we introduce a batched retrieval method that further reduces the server-side computation cost across a batch of queries.
Table~\ref{tab:notation} summarizes the main notation used.
\subsection{System Model and Privacy Goals}
\label{sec:privacy-goal}
Our system model consists of a single server hosting a publicly available vector database and multiple independent clients issuing private queries. We assume that the database is too large for individual clients to store and query efficiently locally. The server constructs a hierarchical index, while each client holds its query vectors, caches a small number of upper-level vectors, and performs local similarity computations to select promising candidates during search. The server is considered semi-honest, meaning it follows the protocol correctly but may attempt to infer information about clients' queries from their interactions. We do not assume trusted server-side hardware, multiple non-colluding servers, or shared mutable state across clients. Instead, clients use Private Information Retrieval (PIR) to retrieve candidate vectors without revealing their queries or search paths. Our goal is to achieve cryptographic query privacy while minimizing server-side computation. Similar to the definition of query privacy in \Tiptoe~\cite[Definition 2.1]{Henzinger2023}, we formally define query privacy as follows:
\begin{definition}[Query Privacy]
For a query string $q \in \{0, 1\}^*$ and an adversarial search service $A$, let $M_{A,q}$ be a random variable representing the messages that the search client sends to the search service when the client searches for string $q$.
We say that a search engine provides query privacy if, for all pairs of strings $q_0, q_1 \in \{0, 1\}^*$ and for all efficient adversaries $A$, the corresponding probability distributions of $M_{A,q_0}$ and $M_{A,q_1}$ are computationally indistinguishable.
\end{definition}
\noindent
\textbf{Privacy Cost.}
Compared to non-private vector search, private vector search incurs additional costs due to the need to hide access patterns and query information. In our experimental comparison of the non-private graph-based method (NGT) \cite{Iwasaki2018} and the private variant based on NGT (\Pacmann), we observe that private search incurs roughly 10 times higher server-side computation cost.
On the Cifar60K dataset, \Pacmann incurs approximately 12 ms per query to achieve 0.9 recall, while NGT reaches near-perfect recall with similar time.
Since recall plateaus beyond a certain point, further improving recall would require  more rounds, leading to much higher latency.
Therefore, the current private vector search methods still lag far behind their non-private counterparts in terms of efficiency and accuracy, motivating the need for a new approach that can achieve better trade-offs.
\subsection{Private Search Protocol}
\label{sec:priv-protocol}
\begin{algorithm}[t]
\caption{Private Vector Search (Online Phase)}
\label{alg:private-search}
\begin{algorithmic}[1]
\Statex \textbf{Client Part:}
\State {\bfseries Input:} Query vector $q \in \mathbb{R}^{d}$, top-level vectors $V^{(0)} \in \mathbb{R}^{n_0 \times d}$, branching factor $b$, tree height $h$, beam width $w$, number of nearest neighbors $k$
\State Initialize max-priority queue $\mathcal{Q} \gets \emptyset$ and $\mathcal{Q}' \gets \emptyset$
\For{$(i,v)$ in $([0,\dots,n_0-1],V^{(0)})$}
  \State Compute inner-product $r \gets \langle v, q \rangle$ \label{alg:search-cache-start}
  \State Enqueue $(r, v)$ into $\mathcal{Q}$
  \State Enqueue $(r, i)$ into $\mathcal{Q}'$ \label{alg:search-cache-end}
\EndFor
\For{$l=1$ to $h$}
  \State $\mathcal{I}_p \gets$ Indices in $\mathcal{Q}'$ with top-$w$ largest similarities\label{alg:index-parent}
  \State $\mathcal{I}_c \gets$ Child indices of nodes in $\mathcal{I}_p$ (branching factor $b_l$) \label{alg:index-children}
  \State Clear priority queue $\mathcal{Q}' \gets \emptyset$
  \State $\llbracket\mathcal{I}_c\rrbracket \gets$ \textbf{PIR.Client.Encode}$(\mathcal{I}_c)$ \label{alg:pir-client-start}
  \State \textbf{Send} indices $\llbracket\mathcal{I}_c\rrbracket$ to server
  \State \textbf{Receive} vectors $\llbracket V^{(l)}_{\mathcal{I}_c}\rrbracket$ from server
  \State $V^{(l)}_{\mathcal{I}_c} \gets$ \textbf{PIR.Client.Decode}$(\llbracket V^{(l)}_{\mathcal{I}_c}\rrbracket)$ \label{alg:pir-client-end}
  \For{$(i, v)$ in $(\mathcal{I}_c, V^{(l)}_{\mathcal{I}_c})$}
    \State Compute inner-product $r \gets \langle v, q \rangle$ \label{alg:client-local-start}
    \State Enqueue $(r, v)$ into $\mathcal{Q}$
    \State Enqueue $(r, i)$ into $\mathcal{Q}'$ \label{alg:client-local-end}
  \EndFor
\EndFor
\State {\bfseries Output:} Vectors in $\mathcal{Q}$ with top-$k$ largest similarities
\setcounter{ALG@line}{0}
\Statex 
\Statex \textbf{Server Part:}
\State {\bfseries Input:} Vectors $V \in \mathbb{R}^{N \times d}$, tree height $h$
\For{$l=1$ to $h$}
  \State \textbf{Receive} indices $\llbracket\mathcal{I}_c\rrbracket$ from client
  \State $\llbracket V^{(l)}_{{\mathcal{I}}_c}\rrbracket \gets$ \textbf{PIR.Server.Retrieve}$(V^{(l)}, \llbracket\mathcal{I}_c\rrbracket)$
  \State \textbf{Send} vectors $\llbracket V^{(l)}_{{\mathcal{I}}_c}\rrbracket$ to client
\EndFor
\end{algorithmic}
\end{algorithm}
Our private vector search protocol consists of two phases: an \emph{offline} phase and an \emph{online} phase, with the former focusing on tree-index construction and PIR preprocessing, and the latter on the interactive search process, which retrieves candidate vectors and returns results.

\smallskip
\noindent
\textbf{Offline Phase.}
The server constructs a hierarchical tree index over the vector database and stores vectors level by level according to this structure. The vectors at the top level (level~0) are sent to the client in plaintext and cached locally, enabling the client to initiate the search without contacting the server. We discuss caching additional levels in Section~\ref{sec:expt-reduce-cost}. Finally, the server and the client perform PIR preprocessing level-by-level as required by the underlying PIR scheme.

\begin{figure}[t]
\centering%
\includegraphics[width=0.7\columnwidth]{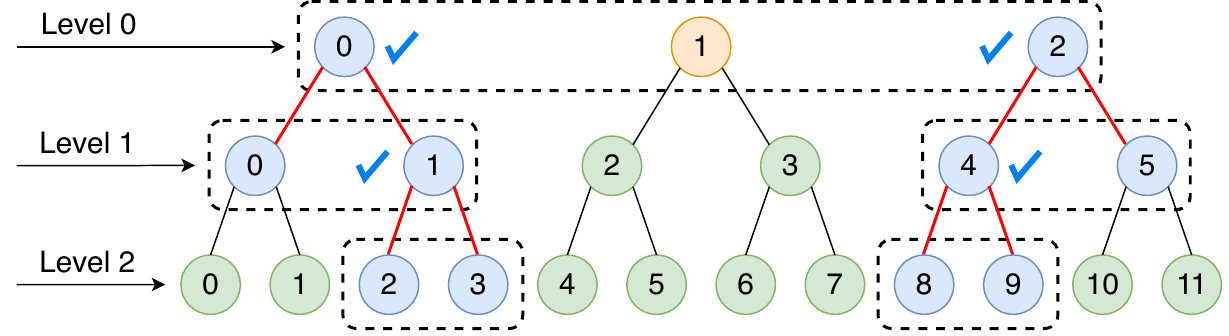}%
\caption{Greedy search with beam width $w=2$.}%
\label{fig:search}%
\end{figure}

\smallskip
\noindent
\textbf{Online Phase.}
The client performs a multi-round search to identify the top-$k$ vectors most similar to a private query vector $q$. The number of rounds equals the height $h$ of the tree, which is logarithmic in the database size $N$ and can be tuned via the branching factor $b$ and the number of nodes $n_0$ at level~0. 
Figure~\ref{fig:search} illustrates an example with tree height $h=2$, branching factor $b=2$, and $n_0=3$ nodes at level~0. The client first computes similarities between the query and the locally cached vectors at level~0, inserting them into a max-priority queue $\mathcal{Q}$ for candidate vectors and a parallel queue $\mathcal{Q}'$ for node indices to be retrieved in the following interaction rounds with the server
(steps~\ref{alg:search-cache-start} to \ref{alg:search-cache-end} in Algorithm~\ref{alg:private-search}).

Assuming beam width $w=2$, the client selects the top-$2$ candidates from $\mathcal{Q}'$ based on similarity scores (step~\ref{alg:index-parent}). Suppose these correspond to nodes $0$ and $2$ at level~0. During the first communication round, the client retrieves their children using PIR. Since the branching factor is $2$, node $0$ has children $\{0,1\}$ and node $2$ has children $\{4,5\}$ at level~1 (step~\ref{alg:index-children}). The client sends the corresponding indices to the server and receives the vectors via PIR (steps~\ref{alg:pir-client-start} to \ref{alg:pir-client-end}). After receiving the vectors, the client computes their similarities locally and updates the priority queue (steps~\ref{alg:client-local-start} to \ref{alg:client-local-end}).
In the second round, the client again selects the top-$2$ candidates, for example nodes $1$ and $4$ (at level 1), and retrieves their children $\{2,3\}$ and $\{8,9\}$ at level~2 using PIR. The process terminates upon reaching the leaf level, after which the client outputs the final top-$k$ results. The complete procedure is shown in Algorithm~\ref{alg:private-search}.

\begin{figure}[t]
\centering%
\includegraphics[width=0.5\columnwidth]{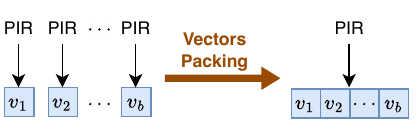}%
\caption{Packing vectors for PIR retrieval.}%
\label{fig:pack}%
\end{figure}

\smallskip
\noindent
\textbf{Vectors Packing.}
Since for each parent node, the client retrieves all its children, we pack these children into a single PIR query to reduce the number of queries. As shown in Figure~\ref{fig:pack}, each child is a $d$-dimensional vector, and the server packs $b$ children into a single $b \cdot d$-dimensional vector. The client retrieves this packed vector and unpacks it locally to obtain the individual child vectors. This packing strategy reduces the number of PIR queries by a factor of $b$.
This packing strategy is natural and comes for free in tree-based retrieval since siblings are stored and retrieved together. In contrast, graph-based retrieval would require $b$ PIR queries to retrieve neighbors of a node as they are not stored contiguously.
Packing can also be applied to graph-based method, however, it does not come for free since it requires additional storage thus incurring additional cost.
We will empirically evaluate the impact of packing on server-side computation in Section~\ref{sec:expt-comparison}.

\smallskip
\noindent
\textbf{Privacy Analysis.}
Using a hierarchical index in a private setting requires care. If fan-out or depth varies across nodes, the server can correlate per-level retrieval volume with which node (and thus which path) the client took, e.g., unusually small or large child accesses can leak information about the search path. To prevent such leakage, we require the tree index structure to be \textit{perfectly balanced}, with any observable retrieval pattern to be independent of the search path.
\begin{definition}[Perfectly Balanced Tree]
\label{def:perfect-balance}
A hierarchical tree is \textit{perfectly balanced} if, at each non-leaf level $l$, every node has exactly the same number of children $b_l$. The number of children may differ across levels, but must be consistent within each level.
\end{definition}
\begin{theorem}[Privacy Guarantee of Perfectly Balanced Tree]
\label{thm:privacy-guarantee}
Consider a private vector search on a perfectly balanced tree. If the underlying PIR scheme provides query privacy, then the server learns no information about the query vector or the search path taken for the client.
\end{theorem}
\begin{proof}
Let $\mathcal{I} = (\mathcal{I}^{(1)}, \mathcal{I}^{(2)}, \ldots, \mathcal{I}^{(h)})$ denote the search path, where $\mathcal{I}^{(l)}$ is the set of indices accessed at level $l$ and $h$ is the tree height. By the perfectly balanced property (Definition~\ref{def:perfect-balance}), at each level $l$, the client retrieves $b_l \cdot w$ vectors corresponding to the children of the $w$ selected parent nodes, where $w$ is the search beam width. This retrieval pattern is identical across all queries, regardless of the actual query vector. Formally, for any two queries $q$ and $q'$ with potentially different search paths $\mathcal{I}$ and $\mathcal{I}'$, the sequence of PIR queries issued by the client retrieves the same number of vectors at each level: $|\mathcal{I}^{(l)}| = |\mathcal{I}^{(l)'}| = b_l \cdot w$ for all $l \in [h]$.
By the security guarantees of the PIR scheme, the server cannot distinguish which nodes are being queried at each level. Since the retrieval size is constant across all queries regardless of their search paths, the server observes an identical sequence of request sizes for any two queries $q$ and $q'$. Thus, the server gains no information about the search path $\mathcal{I}$ or the query vector $q$, establishing query privacy.
\end{proof}
\subsection{Balanced Hierarchical Vector Index}
\label{sec:hier-tree}
\begin{algorithm}[t]
\caption{Perfectly Balanced Indexing}
\label{alg:bala-index}
\begin{algorithmic}[1]
\State {\bfseries Input:} Vectors $V \in \mathbb{R}^{n \times d}$, number of clusters $K$
\State Initialize parent indices $\mathcal{P}\!\gets\![\,]$, child indices $\mathcal{C}\!\gets\![\,]$
\State Target cluster size: $S \gets \lceil n/K \rceil$ \label{alg:cluster-size}
\State (Labels $L$, centroids $\mu$) $\gets$ Constrained $K$-means$(\text{Data}=V, \#\text{Cluster}=K, \text{SizeMax}=S)$ \label{alg:constrained-kmeans}
\For{$k = 0$ to $K-1$}
  \State Indices in cluster $k$: $\mathcal{I}_k \gets [\, i \mid L_i = k \,]$
  \State Cluster sizes: $s_k \gets |\mathcal{I}_k|$
  \State Parent index: $p_k \gets \arg\max_{i \in \mathcal{I}_k} \langle V_i, \mu_k \rangle$ \label{alg:parent-index}
  \State Append $p_k$ to $\mathcal{P}$
  \If{$s_k < S$}
    \State Difference: $\delta \gets S - s_k$ \label{alg:size-diff}
    \State Indices in other clusters: $\mathcal{J}_k \gets [\, i \mid L_i \neq k \,]$
    \State Select indices in $\mathcal{J}_k$ with top-$\delta$ largest $\langle V_i, V_{p_k} \rangle$
    \State Append selected indices to $\mathcal{I}_k$ \label{alg:supp-index}
  \EndIf
  \State child indices: $\mathcal{C}_k \gets \mathcal{I}_k \setminus p_k$ \label{alg:child-index}
  \State Append $\mathcal{C}_k$ to $\mathcal{C}$
\EndFor
\State {\bfseries Output:} Parent indices $\mathcal{P}$ and child indices $\mathcal{C}$
\end{algorithmic}
\end{algorithm}
\begin{algorithm}[t]
\caption{Balanced Hierarchical Tree Indexing}
\label{alg:hier-index}
\begin{algorithmic}[1]
\State {\bfseries Input:} Vectors $V \in \mathbb{R}^{N \times d}$, number of nodes at top-level $n_0$, branching factor $b$
\State $(\mathcal{P}^{(0)}, \mathcal{C}^{(0)}) \gets \text{BalancedIndex}(V, n_0)$ \label{alg:top-level-pb}
\State Initialize hierarchy indices $\mathcal{H} \gets [\mathcal{P}^{(0)}]$
\State Initialize level counter $l \gets 0$
\While{$|\mathcal{C}^{(l)}_0| \ge 3b$} \label{alg:stop-condition}
  \State Initialize parent indices $\mathcal{P}^{(l+1)} \gets [\,]$
  \State Initialize child indices $\mathcal{C}^{(l+1)} \gets [\,]$
  \For{$\mathcal{C}^{(l)}_i$ in $\mathcal{C}^{(l)}$}
    \State $(\widetilde{\mathcal{P}}^{(l+1)}_i, \widetilde{\mathcal{C}}^{(l+1)}_i) \gets \text{BalancedIndex}(V_{\mathcal{C}^{(l)}_i}, b)$ \label{alg:mid-level-pb}
    \State Append $\mathcal{C}^{(l)}_i[\widetilde{\mathcal{P}}^{(l+1)}_i]$ to $\mathcal{P}^{(l+1)}$ \label{alg:mid-level-subparent}
    \State Append $\mathcal{C}^{(l)}_i[\widetilde{\mathcal{C}}^{(l+1)}_i]$ to $\mathcal{C}^{(l+1)}$ \label{alg:mid-level-subchild}
  \EndFor
  \State $l \gets l + 1$
  \State Append $\mathcal{P}^{(l)}$ to $\mathcal{H}$ \label{alg:mid-level-index}
\EndWhile
\State Append $\mathcal{C}^{(l)}$ to $\mathcal{H}$ \label{alg:leaf-level-index}
\State {\bfseries Output:} Hierarchical indices $\mathcal{H}$
\end{algorithmic}
\end{algorithm}
We next describe a hierarchical index for privacy-preserving vector search that satisfies the perfectly balanced property in Definition~\ref{def:perfect-balance}. We first define a perfectly balanced indexing primitive that partitions vectors into clusters of equal size (Algorithm~\ref{alg:bala-index}) and then apply this primitive recursively to construct the full hierarchy (Algorithm~\ref{alg:hier-index}). The size of the resulting index is smaller than graph-based indices, as we do not need to store links between nodes.

\smallskip
\noindent
\textbf{Perfectly Balanced Indexing.}
We develop a perfectly balanced index by first building a hierarchical constrained clustering (e.g., \cite{LevyKramer2018}) and then copy some relevant vectors across clusters so that every cluster contains exactly the same number of vectors.  Given $n$ vectors and a target number of clusters $K$, we set the target cluster size to $S = \lceil n / K \rceil$ (step~\ref{alg:cluster-size} in Algorithm~\ref{alg:bala-index}). Constrained $K$-means  enforces each cluster to contain at most $S$ vectors (step~\ref{alg:constrained-kmeans}). We then post-process each cluster as follows. For a given cluster, we select the vector with the largest inner product with the centroid as the parent index (step~\ref{alg:parent-index}). If the cluster size is smaller than $S$, we supplement it by selecting additional vectors from other clusters that have the largest inner product with the parent vector, until the cluster reaches size $S$ (steps~\ref{alg:size-diff} to~\ref{alg:supp-index}). Our analysis in Section~\ref{sec:cost-analysis} shows how the duplication factor is tightly bounded. While this balancing stage could alternatively be performed by padding underfull clusters with dummy vectors, that would increase server-side computation and reduce search recall. Finally, all remaining vectors in the cluster are designated as child indices (step~\ref{alg:child-index}). As a result, each cluster contains one parent index and exactly $S-1$ child indices. Algorithm~\ref{alg:bala-index} shows the full procedure.

\smallskip
\noindent
\textbf{Hierarchical Index Construction.}
Algorithm~\ref{alg:hier-index} presents how we use the perfectly balanced indexing procedure above to construct a hierarchical tree index that remains balanced at every level. The algorithm is parameterized by two values: the number of nodes at the top level $n_0$ and the branching factor $b$. For simplicity, we use the same $b$ for all levels, but this can be relaxed to allow different branching factors at different levels. The construction follows a recursive approach starting from the top level.  We first apply perfectly balanced indexing to the full vector set $V$ using $n_0$ clusters (step~\ref{alg:top-level-pb}). At lower levels, the number of clusters is set to $b$ (step~\ref{alg:mid-level-pb}). 
The process continues iteratively, building one level at a time and terminating when the number of child indices at the current level falls below $3b$ (step~\ref{alg:stop-condition}). 
As a result, the branching factor at the leaf level is not fixed and may be smaller than $b$ or as large as $3b-1$.
This variable branching factor at the leaf level does not compromise privacy, as the branching factor $b_h$ still satisfies the perfectly balanced property (Definition~\ref{def:perfect-balance}).
The parent indices from each cluster are collected (step~\ref{alg:mid-level-subparent}) and their corresponding child indices are saved for the next level (step~\ref{alg:mid-level-subchild}). 
Since these indices are only the local ones, we need to map them back to the global indices of the original vector set.
After processing all clusters at the current level, the resulting parent indices are appended to the hierarchical index structure $\mathcal{H}$ (step~\ref{alg:mid-level-index}). Once the stopping condition is met, the remaining child indices form the leaf level (step~\ref{alg:leaf-level-index}). 
The final index $\mathcal{H}$ forms a balanced tree that supports efficient and privacy-preserving vector search.
\subsection{Server-Side Computation Cost}
\label{sec:cost-analysis}
We analyze the total server-side computation cost of \SPRINT and compare it with \Pacmann, as server computation dominates the latency of private retrieval. We first analyze the cost under PIR schemes without preprocessing, then discuss the PIR schemes with preprocessing (e.g., PianoPIR~\cite{Zhou2024}), and finally consider the impact of batch PIR techniques. We also discuss the impact of our vector packing approach, parameterizing the hierarchical index to minimize server-side computation, and how to reduce the cost.

\smallskip
\noindent
\textbf{Cost Analysis of \Pacmann.}
\Pacmann employs a proximity graph-based index. In each round, the client retrieves all neighbors of the current $w$ candidates. Under PIR without preprocessing and assuming each node has $b$ neighbors, the server's cost is $\Theta(bwN)$ per round. Since \Pacmann performs $h$ rounds, the total server computation cost is $\Theta(hbwN)$. Under PIR with preprocessing, such as PianoPIR~\cite{Zhou2024}, the cost can be reduced to sublinear in $N$, i.e., $\tilde{O}(hbw\sqrt{N})$. With batch PIR techniques~\cite{Ishai2004}, the server can process $bw$ retrievals in $\tilde{O}(\sqrt{bwN})$ time. Therefore, the total server-side computation cost for \Pacmann becomes $\tilde{O}(h\sqrt{bwN})$, which scales linearly with the number of rounds $h$ since the retrieval interactions are sequential.

\smallskip
\noindent
\textbf{Cost Analysis of \SPRINT.}
In contrast, \SPRINT employs a balanced tree index in which the dataset is organized level by level. At level $l$, the PIR cost depends only on the vectors stored at that level, whose size we denote by $n_l$ (instead of the total number of vectors $N$). We first analyze the cost \emph{without packing}, and then discuss the impact of packing.
In each round, the client retrieves the children of the current $w$ candidate nodes, resulting in a server-side computation cost of $\Theta(bwn_l)$ at level $l$ under PIR without preprocessing, where $b$ is the branching factor. Since the total number of nodes summed across all levels (level 0 skipped) is $\sum_{l=1}^h n_l=O(N)$ (even with some duplication introduced to enforce perfect balance), the overall server-side computation cost is $\Theta(bwN)$, independent of the number of interaction rounds $h$. Under PIR with preprocessing, the per-level cost can be reduced to $\tilde{O}(bw\sqrt{n_l})$.
Then we have $\sum_{l=1}^h \sqrt{n_l}= \sum_{l=1}^h \sqrt{n_0 b^l}=  \sqrt{n_0}\sum_{l=1}^h b^{l/2}= \sqrt{n_0 b}(b^{h/2}-1)/(\sqrt{b}-1)=O(\sqrt{n_0 b^h})=O(\sqrt{N})$. Therefore, the total server-side computation cost is $\tilde{O}(bw\sqrt{N})$. With batch PIR techniques, the server can process $bw$ retrievals in $\tilde{O}(\sqrt{bw n_l})$ time at level $l$, and the total server-side computation is now $\tilde{O}(\sqrt{bwN})$, still independent of $h$.

\smallskip
\noindent
\textbf{Cost Analysis of \SPRINT with Packing.}
At level $l$, the $n_l$ child vectors are grouped by parent, so the PIR database contains $n_l/b$ packed records, each of dimension $bd$. The client has $w$ candidate parent nodes and retrieves one packed record per parent, reducing the number of requested records from $bw$ to $w$. If we use the record-count cost model above, which treats each PIR record as a unit-cost item, the packed per-level costs are $\Theta(wn_l/b)$ without preprocessing, $\tilde{O}(w\sqrt{n_l/b})$ with preprocessing but without batch PIR, and $\tilde{O}(\sqrt{wn_l/b})$ with batch PIR. Summing over all levels gives total costs of $\Theta(wN/b)$, $\tilde{O}(w\sqrt{N/b})$, and $\tilde{O}(\sqrt{wN/b})$, respectively. However, these record-count bounds omit the cost of the vector dimension $d$. If the PIR scheme's server-side computation scales linearly with the record dimension, such additional cost must be included. For example, under PIR without preprocessing, the server processes $bd$-dimensional records, so its per-level cost is $\Theta(bd\cdot wn_l/b)=\Theta(dwn_l)$. PianoPIR's server-side computation is also linear in the database item length. Therefore, its packed per-level costs are $\tilde{O}(bd\cdot w\sqrt{n_l/b})=\tilde{O}(dw\sqrt{bn_l})$ without batch PIR and $\tilde{O}(bd\sqrt{wn_l/b})=\tilde{O}\left(d\sqrt{bwn_l}\right)$ with batch PIR. Summed across levels, the dimension-aware bounds are $\Theta(dwN)$ without preprocessing, $\tilde{O}(dw\sqrt{bN})$ with preprocessing but without batch PIR, and $\tilde{O}(d\sqrt{bwN})$ with batch PIR. The first two improve over the corresponding un-packed bounds by factors of $b$ and $\sqrt{b}$, while the batched bound matches the un-packed dimension-aware cost. Thus, packing reduces the number of PIR records and queries; its effect on server computation depends on the PIR scheme and how its cost scales with the payload dimension. We empirically evaluate the impact of packing on server-side computation in Section~\ref{sec:expt-comparison}.

\smallskip
\noindent
\textbf{PIR-Aware Index Parameterization.}
The tree structure is parameterized by the branching factor $b$ and the number of nodes at the top level $n_0$. Based on the previous PIR cost analysis, we can model the total server-side computation cost as a function of $b$ (with $n_0$ fixed) and find the value of $b$ that minimizes the total cost.
We suppress $w$ and $d$ in the cost expressions, as they are independent of $b$.
Lower-order logarithmic factors hidden in the $\tilde{O}$ notation are also omitted.
With packing, the per-level cost is then proportional to $\sqrt{bn_l}$. For an ideal $b$-ary tree, $n_l=n_0b^l$, so summing over all levels gives
$C(b)\propto\sum_{l=1}^{h}\sqrt{bn_l}=\sqrt{bn_0}\sum_{l=1}^{h}b^{l/2}
=\sqrt{bn_0}(b^{(h+1)/2}-\sqrt{b})/(\sqrt{b}-1)$.
The height $h$ depends on $b$ and must be included when optimizing the cost. Let $M$ denote the total number of nodes in the ideal tree, including level 0. Then $M=\sum_{l=0}^{h}n_l=n_0(b^{h+1}-1)/(b-1)$, thus $b^{h+1}=1+(b-1)M/n_0$.
Substituting this relation into the cost expression gives
$C(b)\propto\sqrt{bn_0}
\frac{\sqrt{1+(b-1)M/n_0}-\sqrt{b}}
{\sqrt{b}-1}$.
For $M\gg n_0$, the dominant term is
$C(b)\approx\sqrt{bn_0}
\frac{\sqrt{(b-1)M/n_0}-\sqrt{b}}
{\sqrt{b}-1}
\approx\sqrt{bn_0}
\frac{\sqrt{(b-1)M/n_0}}
{\sqrt{b}-1}
=\sqrt{M}\frac{\sqrt{b(b-1)}}{\sqrt{b}-1}$.
Let $f(b)=\sqrt{b(b-1)}/(\sqrt{b}-1)$, then $C(b)\propto \sqrt{M}f(b)$, and we can minimize $f(b)$ to minimize the server-side computation cost. 
Let $x=\sqrt{b}$, then
$f(x)=x\sqrt{x^2-1}/(x-1)$, taking the derivative and setting it to zero gives $x^*=(1+\sqrt{5})/2$. Therefore,
$b^*=(3+\sqrt{5})/2\approx 2.618$.
Since the branching factor must be an integer, this asymptotic model favors $b=3$. 
However, the actual $b^*$ may slightly differ due to drop of logarithmic factors and the branching factor at the leaf level may not be exactly $b$. We evaluate the impact of $b$ empirically in Section~\ref{sec:expt-branch}.

\smallskip
\noindent
\textbf{Reducing the Costs.}
We propose two strategies to further reduce the number of interaction rounds and amount of server-side computation. First, the client and server may agree in advance on a fixed number of search rounds, which does not need to equal the tree height $h$. For example, if the client opts to perform only $h-1$ rounds, it can stop after reaching level $h-1$ and return the best candidates seen so far. 
This reduces interaction rounds by one, and server-side computation by at least a factor of two since the branching factor satisfies $b \geq 2$. The trade-off is only a slight drop in retrieval accuracy, as the search terminates earlier.

Note that early termination does not affect privacy because the number of rounds is a fixed, pre-agreed protocol parameter (e.g., $h$, or $h-1$, and so on) between client and server, and does not depend on the query. Therefore, no information is leaked through the number of rounds. If the client and server agree to perform $h-1$ rounds, the server will always observe $h-1$ rounds of interaction regardless of the query, thus maintaining privacy. The same logic applies to any fixed number of rounds less than $h$.

The second strategy is to cache additional upper levels of the tree on the client side. 
This allows the client to perform more computation locally before issuing PIR queries, reducing both communication rounds and server-side computation. 
Moreover, caching extra levels improves retrieval accuracy since the client can evaluate more candidates without server interaction. 
Section~\ref{sec:expt-reduce-cost} evaluates both strategies empirically.

\smallskip
\noindent
\textbf{Quantifying the Cost of Duplication.}
We remark that the duplication is a modest optimization that comes ``for free'' in our implementation (the duplicated vectors can be viewed as ``padding'' to ensure a uniform tree structure). The duplication rate is low and tightly bounded by construction. It is controlled by the constrained $k$-means, since we set the maximal cluster size to $s=\lceil n/k \rceil$, where $n$ is the dataset size and $k$ is the number of clusters.
Let $n=p* k+r$, then $s=p$ if $r=0$ (no duplication) else $s=p+1$. Therefore, the number of duplicated vectors is $\Delta=k*(p+1)-n=k-r$ when $r>0$, which means $\Delta \le k-1$.
At the top layer, $k=n_0$; at other layers, $k=b$. For arbitrary $N$, $n_0$, and $b$, the duplication number in the worst case is $O(N)$ since the duplication number at each level is $O(n_l)$. However, in practice, the duplication number is much smaller than $N$ since we set $b=2$ (no duplication if the number of vectors in the cluster is even and only one duplication if the number of vectors in the cluster is odd) and $n_0=100$ (much smaller than $N$).
Table~\ref{tab:duplication} reports the duplication rate for $n_0=100$ and $b=2$ on three datasets, which is up to 12\%. The number of duplicated vectors is much less than the dataset size.
\begin{table}[t]
\caption{Duplication rate of perfectly balanced indexing.}
\label{tab:duplication}
\centering
\begin{tabular}{cccc}
	\toprule
	Dataset & \# Vectors & \# Nodes & Duplication \\
	\midrule
  Cifar60k & 60,000	& 63,900 & 6.5\% \\
  Yahoomusic & 136,736 & 153,500 & 12.3\% \\
  UKBench	& 1,097,907 & 1,228,700	& 11.9\% \\
	\bottomrule
\end{tabular}
\end{table}
\subsection{Batch Queries}
\label{sec:batch-query}
\begin{algorithm}[t]
\caption{Batched Private Vector Search (Client Part)}
\label{alg:batch-private-search}
\begin{algorithmic}[1]
\State {\bfseries Input:} Query batch $Q=\{q_1,\ldots,q_m\}\subset\mathbb{R}^{d}$, top-level vectors $V^{(0)}$, branching factor $b$, tree height $h$, beam width $w$, number of nearest neighbors $k$
\State Initialize max-priority queue $\mathcal{Q}_1,\ldots,\mathcal{Q}_m$ and  $\mathcal{Q}' \gets \emptyset$ \label{alg:batch-pq-init}
\For{$(i,v)$ in $([0,\ldots,n_0-1],V^{(0)})$}
  \For{$j=1$ to $m$}
    \State Compute inner-product $r_j \gets \langle v,q_j\rangle$
    \State Enqueue $(r_j,v)$ into $\mathcal{Q}_j$
  \EndFor
  \State Enqueue $(\max_j r_j,i)$ into $\mathcal{Q}'$
\EndFor
\For{$l=1$ to $h$}
  \State $\mathcal{I}_p \gets$ Indices in $\mathcal{Q}'$ with top-$w$ largest similarities
  \State $\mathcal{I}_c \gets$ Child indices of nodes in $\mathcal{I}_p$ (branching factor $b_l$)
  \State Clear priority queue $\mathcal{Q}' \gets \emptyset$
  \State $\llbracket\mathcal{I}_c\rrbracket \gets \textbf{PIR.Client.Encode}(\mathcal{I}_c)$ \label{alg:batch-pir-start}
  \State \textbf{Send} indices $\llbracket\mathcal{I}_c\rrbracket$ to server
  \State \textbf{Receive} vectors $\llbracket V^{(l)}_{\mathcal{I}_c}\rrbracket$ from server
  \State $V^{(l)}_{\mathcal{I}_c} \gets$ \textbf{PIR.Client.Decode}$(\llbracket V^{(l)}_{\mathcal{I}_c}\rrbracket)$ \label{alg:batch-pir-end}
  \For{$(i,v)$ in $(\mathcal{I}_c,V^{(l)}_{\mathcal{I}_c})$}
    \For{$j=1$ to $m$} \label{alg:batch-maintain-pq-start}
      \State Compute inner-product $r_j \gets \langle v,q_j\rangle$ 
      \State Enqueue $(r_j,v)$ into $\mathcal{Q}_j$
    \EndFor \label{alg:batch-maintain-pq-end}
  \State Enqueue $(\max_j r_j,i)$ into $\mathcal{Q}'$ \label{alg:batch-share-pq-update}
  \EndFor
\EndFor
\State {\bfseries Output:} Vectors in $\mathcal{Q}_j$ with top-$k$ largest similarities per query.
\end{algorithmic}
\end{algorithm}
In practice, clients may have multiple query vectors to search for.
For instance, one user question might be mapped into the retrieval of multiple queries based on different subsets of keywords. 
If each query is processed independently, the total server computation cost scales linearly with the number of queries.
Instead, we can batch multiple query vectors at the client side, and the server processes the corresponding PIR queries simultaneously. This can be more efficient than processing each query independently. Batch processing may require retrieving more candidate nodes in each round using a larger beam width. It allows us to utilize batch PIR techniques, which scale sublinearly with the number of retrievals, thus reducing the overall server computation cost compared to processing each query independently.

Specifically, for a batch of $m$ query vectors, the client can perform the search for all queries in parallel, maintaining separate priority queues $\mathcal{Q}_j$ for query $q_j$ and a shared priority queue $\mathcal{Q}'$ for candidate nodes (step~\ref{alg:batch-pq-init} in Algorithm~\ref{alg:batch-private-search}). In each round, the client retrieves the candidate nodes for all queries together using batch PIR (steps~\ref{alg:batch-pir-start} to~\ref{alg:batch-pir-end}), and updates the priority queues for each query accordingly (steps~\ref{alg:batch-maintain-pq-start} to~\ref{alg:batch-maintain-pq-end}). 
To avoid redundant retrievals, the client can maintain a shared priority queue $\mathcal{Q}'$ that tracks the maximum similarity across all queries for each candidate node (step~\ref{alg:batch-share-pq-update}). When selecting candidates for the next round, the client can select nodes based on the maximum similarity across all queries, rather than selecting separately for each query.
This approach allows us to reduce the cost of PIR across multiple queries.
The whole procedure is shown in Algorithm~\ref{alg:batch-private-search}. We evaluate the performance of batch queries in Section~\ref{sec:expt-batch}.

\SPRINT and prior work (\Tiptoe and \Pacmann) use batch PIR in the single-query setting to retrieve multiple candidate vectors per private retrieval round. The additional form of batching we consider here processes a group of query vectors together, and shares the retrieval process and the retrieved candidate vectors across them. 
This also reduces the amortized PIR retrieval cost by sharing the same retrieved vectors across the query group. The number of PIR retrievals per round remains independent of the batch size.
Our approach can be used to extend other private vector search methods to support this form of batching, with some additional engineering.
\section{Empirical Evaluation}
\label{sec:expt}
\begin{table}[t]
\caption{Dataset statistics.}
\label{tab:data-stats}
\centering
\begin{tabular}{cccc}
	\toprule
	Datasets & Dimension & \# Vectors & \# Queries \\
	\midrule
	Cifar60K   & 512 & 60K  & 1K \\
	Yahoomusic & 300 & 137K & 1K \\
    UKBench    & 128 & 1M   & 200 \\
	\bottomrule
\end{tabular}
\end{table}
We evaluate the performance of \SPRINT on real-world datasets, Cifar60K, Yahoomusic, and UKBench~\footnote{\url{https://www.cse.cuhk.edu.hk/systems/hash/gqr/datasets.html}}. 
Their statistics are summarized in Table~\ref{tab:data-stats}. We first study the impact of key parameters. We then examine strategies for reducing the cost. Finally, we compare \SPRINT with state-of-the-art private vector search methods.
The code is available at \url{https://github.com/xuefeng-xu/sprint}.
\subsection{Effect of Parameters}
\label{sec:expt-params}
\begin{figure*}[t]
\centering%
\includegraphics[width=\figwidth]{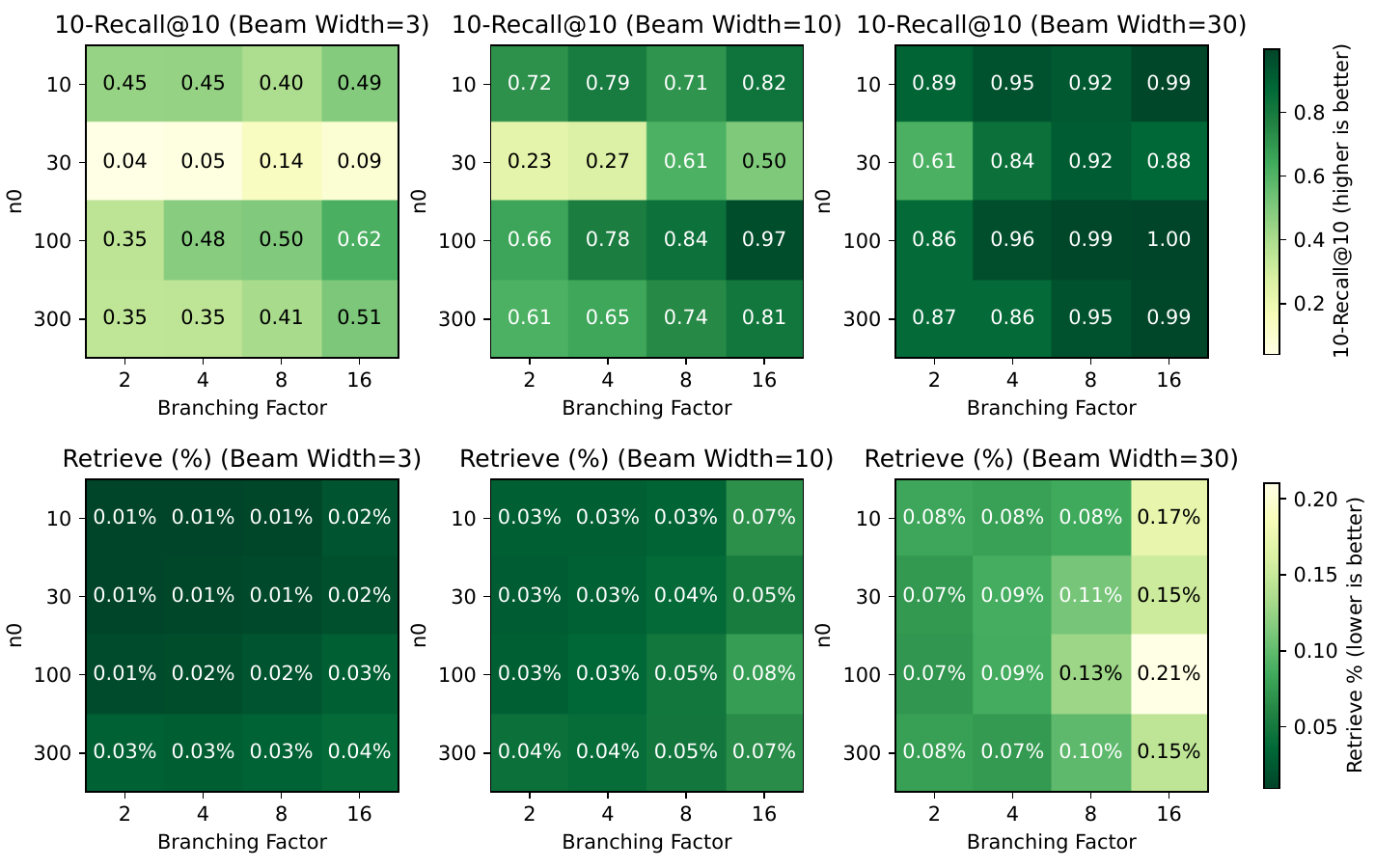}%
\caption{Heatmap of recall and retrieval amount on UKBench dataset.}%
\label{fig:heatmap-ukbench}%
\end{figure*}
\begin{figure*}[t]
\centering%
\includegraphics[width=\figwidth]{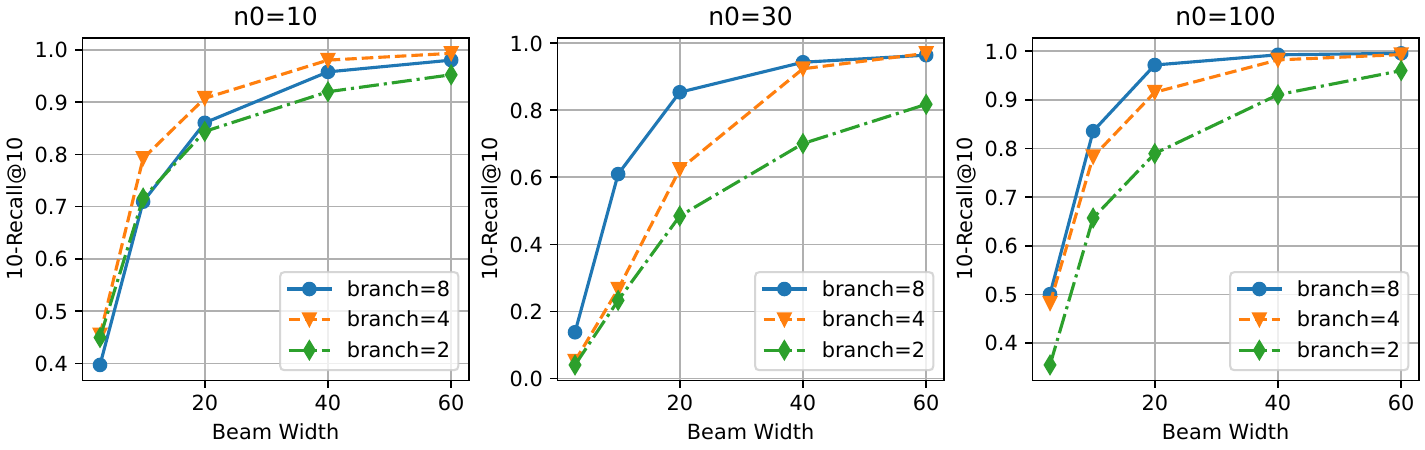}%
\caption{Recall vs. Beam Width on UKBench dataset.}%
\label{fig:beamwidth-ukbench}%
\end{figure*}
SPRINT has three key parameters: the number of cached top-level nodes $n_0$, the branching factor $b$, and the beam width $w$. We study their impact on retrieval accuracy, measured by 10-Recall@10, and on retrieval amount, defined as the fraction of database vectors retrieved during search. For fairness, cached top-level nodes are also included in the retrieval amount. Figure~\ref{fig:heatmap-ukbench} presents heatmaps of recall and retrieval amount on the UKBench dataset. 

We make the following observations.
First, the branching factor $b$ has a positiveimpact on recall, since the retrieval amount increases slightly as $b$ grows and more vectors are retrieved in each round.
Second, a larger $n_0$ does not necessarily improve recall, although it increases the number of candidates at the top level, it also increases the difficulty of finding the best candidates in the subsequent levels, as each round we only select the top-$w$ candidates at each level.
Third, beam width is the most influential parameter: increasing $w$ substantially improves recall, with diminishing returns beyond a certain point.
Figure~\ref{fig:beamwidth-ukbench} further illustrates this trend. Based on these results, we recommend choosing moderate values of $n_0$ and $b$ to balance interaction rounds, and tuning $w$ to achieve the desired accuracy-efficiency trade-off.
\subsection{PIR-aware Branching Factor Selection}
\label{sec:expt-branch}
\begin{figure}[t]
\centering%
\includegraphics[width=0.3\columnwidth]{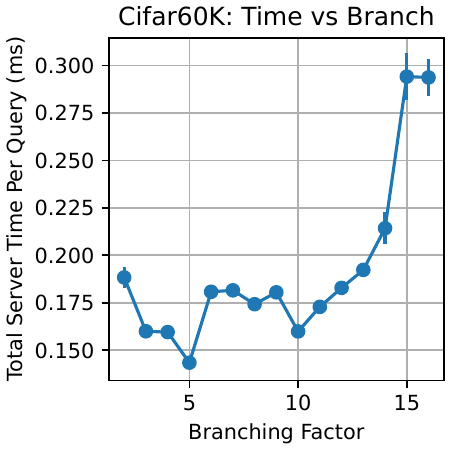}%
\quad
\includegraphics[width=0.3\columnwidth]{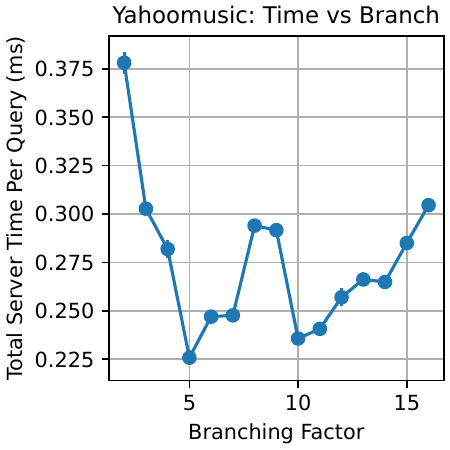}%
\caption{Total Server-side Computation Time vs. Branch.}%
\label{fig:time-branch}%
\end{figure}
In Section~\ref{sec:cost-analysis}, we analyzed the total server-side computation cost as a function of the branching factor $b$. 
Recall that we derived an asymptotic model that predicts the optimal branching factor to be $b^*=3$, which suggests that a small branching factor is beneficial for minimizing server-side computation cost while maintaining high retrieval accuracy.
We now empirically evaluate this relationship. We fix $n_0=100$ and $w=4$, and vary $b$ from 2 to 16. 
Figure~\ref{fig:time-branch} shows the total server-side computation time per query for different values of $b$ on the Cifar60K and Yahoomusic datasets. 
The measured minima is $b=5$ for both datasets, which is slightly larger than the predicted $b^*=3$. We recommend $b=3$ as a starting point, then tuning nearby values (e.g., $b\in\{2,4,5\}$) for the target dataset.
\subsection{Progressive Search and Client-Side Caching}
\label{sec:expt-reduce-cost}
\begin{figure*}[t]
\centering%
\includegraphics[width=\figwidth]{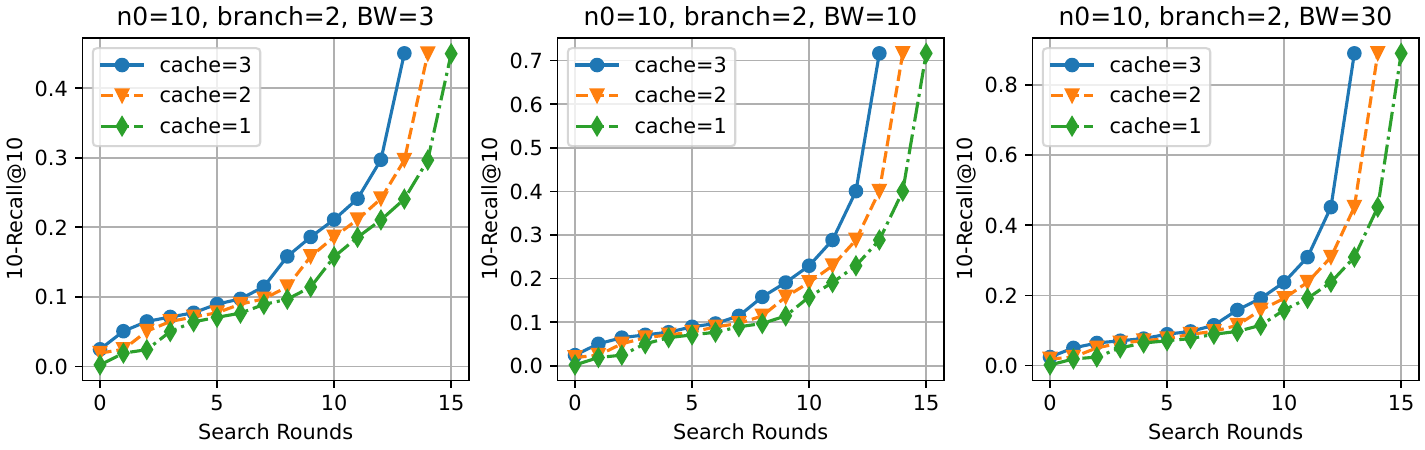}%
\caption{Effect of Cached Depth on UKBench dataset.}%
\label{fig:cache-ukbench}%
\end{figure*}
The first strategy is to stop the search before reaching the leaf level. For example, if the tree has height $h$, the client may choose to stop after $h-1$ or $h-2$ rounds of interaction. The second strategy is to cache additional upper levels of the tree at the client side.
Figure~\ref{fig:cache-ukbench} shows the effect of both strategies on the UKBench dataset. The early stopping strategy reduces the number of rounds, but with a large drop in recall since the second-to-last level and the leaf level contain the most vectors. Caching one or two extra levels improves recall, as the client can evaluate more candidates locally. 
Overall, both strategies can reduce server-side computation cost and reducing interaction rounds, but caching extra levels is more effective in maintaining high recall.
\subsection{Comparison with Prior Work}
\label{sec:expt-comparison}
\begin{figure*}[t]
\centering%
\includegraphics[width=0.333\figwidth]{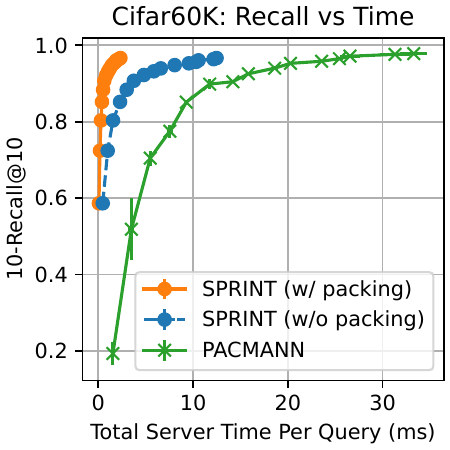}%
\includegraphics[width=0.333\figwidth]{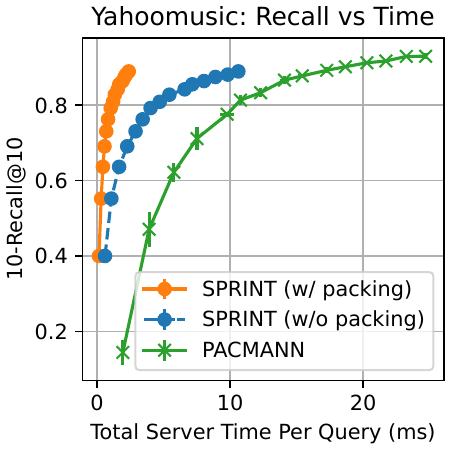}%
\includegraphics[width=0.333\figwidth]{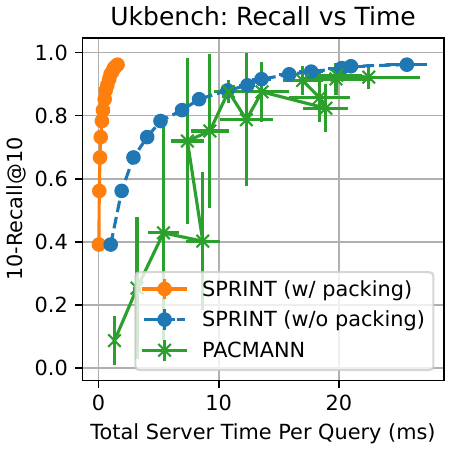}%
\caption{Recall vs. Total Server-Side Computation Time.}%
\label{fig:recall-time}%
\end{figure*}
\begin{table}[t]
\caption{Online Server-Side Computation and Communication Comparisons when 10-Recall@10$\approx$0.9.}
\label{tab:comm-comp}
\centering
\begin{tabular}{ccccc}
	\toprule
	Datasets & Method & \# Rounds & Comp. & Comm. \\
	\midrule
  \multirow{2}{*}{Cifar60K}
  & \Pacmann & 12 & 11.75 ms & 2.54 MB \\
  & \SPRINT & \textbf{4} & \textbf{0.64 ms} & 1.52 MB \\
  \midrule
  \multirow{2}{*}{Yahoomusic} 
  & \Pacmann & 20 & 17.27 ms & 2.71 MB \\
  & \SPRINT & \textbf{5} & \textbf{2.56 ms} & 5.72 MB \\
  \midrule
  \multirow{2}{*}{UKBench} 
  & \Pacmann & 15 & 9.11 ms & 1.25 MB \\
  & \SPRINT & \textbf{6} & \textbf{0.84 ms} & 2.33 MB \\
	\bottomrule
\end{tabular}
\end{table}
\begin{table}[t]
\caption{Time breakdown when 10-Recall@10$\approx$0.9.}
\label{tab:time-breakdown}
\centering
\begin{tabular}{ccccc}
	\toprule
	Datasets & Server & Client & Ser/Des & Total \\
	\midrule
  Cifar60K & 0.64 ms & 0.43 ms & 1.65 ms & 2.71 ms \\
  Yahoomusic & 2.56 ms & 0.85 ms & 6.66 ms & 10.07 ms \\
  UKBench & 0.84 ms & 0.43 ms & 2.69 ms & 3.96 ms \\
	\bottomrule
\end{tabular}
\end{table}
We focus on server-side computation time and retrieval accuracy (recall) when comparing with other methods, as these are the most critical factors in private vector search. We evaluate server wall-clock time on a local Rocky Linux 9.8 system with an Intel Xeon W-2245 3.90GHz CPU and 512GB RAM. We then show the breakdown of server-side computation time, client-side computation time, and serialization/deserialization time. 
We omit modeling the network latency as it is dependent on the communication bandwidth and the network environment, which can vary widely.

We compare \SPRINT with \Pacmann~\cite{Zhou2025}, a state-of-the-art private vector search method based on graph indices. \Tiptoe~\cite{Henzinger2023} is another recent private vector search method, but it relies on homomorphic encryption for server-side distance computation, whereas \SPRINT uses lightweight PIR (same as \Pacmann) for vector retrieval. 
Because \Pacmann reports substantially higher computation costs for \Tiptoe, we do not duplicate this exercise, as it is already shown to be prohibitively high. 
Instead, we focus on comparing both recall and server-side computation time for \SPRINT and \Pacmann.

To ensure a fair comparison, we use the same PIR scheme, PianoPIR~\cite{Zhou2024} (single thread), as in \Pacmann, as well as the same PIR parameters, e.g., the failure probability is set to $2^{-8}$. 
Since \Pacmann operates on Euclidean distance while \SPRINT uses inner product, we preprocess the database and queries accordingly following the standard transformation \cite[Table~2]{Douze2024}.
For query vectors, $q'\leftarrow [q;0]$ and for database vectors, $v'\leftarrow [v;\sqrt{\alpha^2-\|v\|^2}]$, where $q'$ and $v'$ are the transformed vectors, $\alpha \ge \max_{v\in V}\|v\|_2$ is a constant.
For \Pacmann, we fix the number of neighbors for the graph $b=32$, the number of parallel searches $p=3$, and only vary the number of graph hops (rounds) from 2 to 30 with a step size of 2. For \SPRINT, we fix the number of top-level nodes $n_0=100$, the branching factor $b=4$, so the number of rounds is determined by the tree height $h$.
We then vary the beam width $w$ from 2 to 30 with a step size of 2. We report the average results over 3 runs for all queries in each dataset. We also test the packing strategy in \SPRINT.

The recall-efficiency results are shown in Figure~\ref{fig:recall-time}.
First, we observe that the packing siblings technique in \SPRINT drastically reduces the server-side computation compared with no packing, while maintaining the same recall. This is because the packing technique allows for efficient processing of multiple vectors in a single PIR operation.
Second, even without packing, \SPRINT consistently outperforms \Pacmann in terms of the recall-efficiency trade-off curve. This is due to the hierarchical structure, since \SPRINT only needs to process a subset of the database at each level, while \Pacmann must deal with the entire graph in each round. Since the database size is the dominant factor in PIR cost, reducing the database size at each level significantly reduces the server-side computation cost.

Table~\ref{tab:comm-comp} summarizes the number of rounds, server-side computation time, and communication cost for both methods when achieving a recall of approximately 0.9. \SPRINT not only has fewer interaction rounds, but also significantly reduces the server-side computation time while maintaining comparable communication costs compared to \Pacmann.
Table~\ref{tab:time-breakdown} further breaks down the total time into server-side computation, client-side computation, and serialization/deserialization time (including the message from the client to the server and the response from the server to the client) for \SPRINT. The results show that serialization/deserialization time is the largest component of the total time, followed by server-side computation, and then client-side computation. This is because the $\tilde{O}(N)$ communication cost of the underlying PianoPIR scheme, which is relatively high, dominates the overall time. The server-side computation time is the second largest factor, while client-side computation time is relatively small.
\subsection{Batch Queries}
\label{sec:expt-batch}
\begin{figure*}[t]
\centering%
\includegraphics[width=0.333\figwidth]{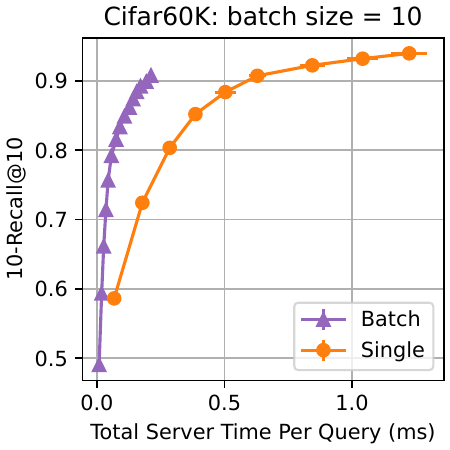}%
\includegraphics[width=0.333\figwidth]{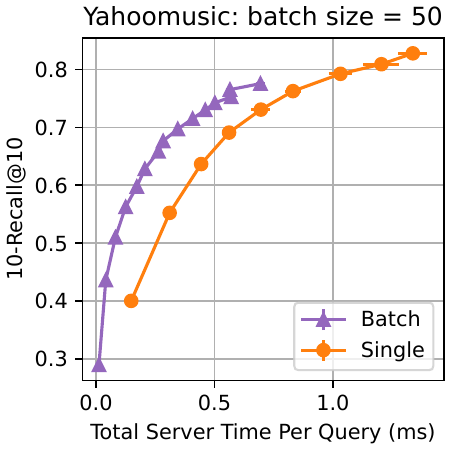}%
\includegraphics[width=0.333\figwidth]{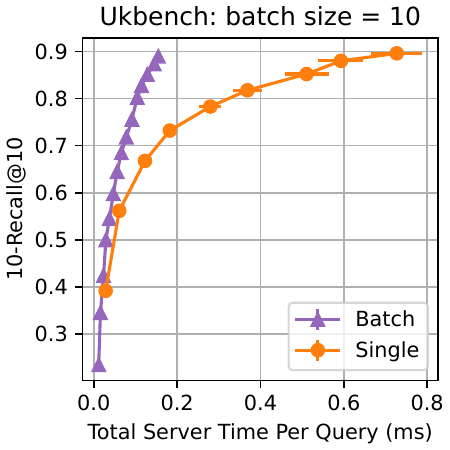}%
\caption{Batch vs. Single Processing Trade-offs.}%
\label{fig:batch}%
\end{figure*}
We evaluate the performance of batch queries as described in Section~\ref{sec:batch-query}. We compare the recall and (amortized) total server-side computation time per query by varying the beam width $w$ for both settings. For batch queries, we set the batch size to 10 for Cifar60K and UKBench, and 50 for Yahoomusic, then process batches of queries to compute the average recall and amortized server time per query. For single queries, we process each query independently and compute the average recall and server time per query.

Figure~\ref{fig:batch} shows the results. We observe that batch queries achieve much better recall-efficiency trade-offs than single queries. For example, on the UKBench dataset, batch queries achieve a recall of 0.9 with around 3 ms of amortized server time per query, while single queries require around 15 ms to reach the same recall. 
This demonstrates that batching improves the recall-efficiency trade-off by reducing server-side computation for a given recall level, and achieving higher recall under the same computation budget. On Cifar60K and UKBench, even small batches (e.g., 10) provide significant gains over single-query processing, while Yahoomusic benefits more from larger batches (e.g., 50).

Moreover, our current evaluation considers \textit{single-vector} paradigm, i.e., each query and document is represented by a single vector in a shared
vector space. For \textit{multi-vector} paradigm \cite{Khattab2020}, where each query and document is represented by multiple vectors, our batch query method can treat a set of vectors for each query as a single batch. This supports further efficiency improvements, as the set of vectors are highly correlated and can share the same retrieved candidate vectors.
\section{Discussion}
\label{sec:discussion}
\noindent
\textbf{Integrating Quantization.}
Vector Quantization methods \cite{Tuncel2002,Douze2011} are used to reduce storage and accelerate distance computation in ANN systems. It partitions vectors into subspaces and quantizes each subspace independently. 
Our method can incorporate quantization to further reduce communication and computation costs. Specifically, the server can transmit the codebooks to the client during the offline phase. During search, the server stores and sends compressed vectors, while the client computes approximate distances using the codebooks. To improve accuracy, the client can then retrieve the original vectors using PIR for reranking.

\smallskip
\noindent
\textbf{Extensions to Other Query Types.}
The separation of private retrieval and client-side computation makes \SPRINT adaptable to additional query types. For multi-vector queries~\cite{Khattab2020}, the batch query mechanism can retrieve shared candidates for multiple query vectors, followed by client-side aggregation of their similarity scores. Similarly, retrieved candidates can be reranked locally using specific scoring functions without additional secure similarity computations on the server.
Filtered search \cite{Ferhatosmanoglu2001a,Li2025} can be supported by incorporating attribute information into the index construction and using it during client-side candidate selection. For example, we additionally store attribute histograms for the children of each node. During search, the client uses these histograms to decide which candidate nodes to explore based on the desired attributes. In contrast, adding attribute-based filtering to graph-based methods can be challenging, since no hierarchy is present to organize attribute information systematically.
Range and threshold queries could also be approximated by applying the corresponding predicates to retrieved candidates. However, guaranteeing complete results would require additional mechanisms. These extensions are not evaluated in this work and remain directions for future investigation.

\smallskip
\noindent
\textbf{Limitations.}
A limitation of balanced tree-based indexing is the difficulty of supporting dynamic updates, which may require restructuring to maintain balance. While a simple workaround is to pad deleted entries with dummy vectors and replace replicated vectors with newly inserted ones, designing effective dynamic balancing mechanisms remains an avenue for further exploration. Dynamic updates also pose challenges for PIR, as most existing schemes assume a static database. Supporting efficient updates for query privacy is an open problem.
\section{Conclusion}
\label{sec:conclusion}
Efficient vector search under strong privacy guarantees is a challenging problem. Since PIR requires heavy server-side computation, existing private vector search methods either sacrifice accuracy or incur prohibitively high computational cost. 
\SPRINT addresses this systems challenge by separating candidate selection from private retrieval. The balanced hierarchy and sibling packing reduce the cost of each retrieval, while the level-partitioned structure keeps total server-side computation sublinear under preprocessing-based PIR without an additional multiplicative dependence on search depth.
The resulting framework provides tunable interaction rounds, progressive results, and efficient batch query processing while preserving query privacy.
Experiments demonstrate favorable accuracy-efficiency trade-offs compared with existing private vector search methods, as well as substantial reductions in amortized server-side computation through batching. The index structure and separation of retrieval from client-side processing also provide a foundation for extending \SPRINT to more complex query workloads.
\bibliography{sprint}
\bibliographystyle{apalike}
\newpage
\appendix
\onecolumn
\input{appendix}
\end{document}

%% file: appendix.tex
\section{Experiments on UKBench}
\label{sec:expt-ukbench}
\begin{figure}[ht]
\centering%
\includegraphics[width=\textwidth]{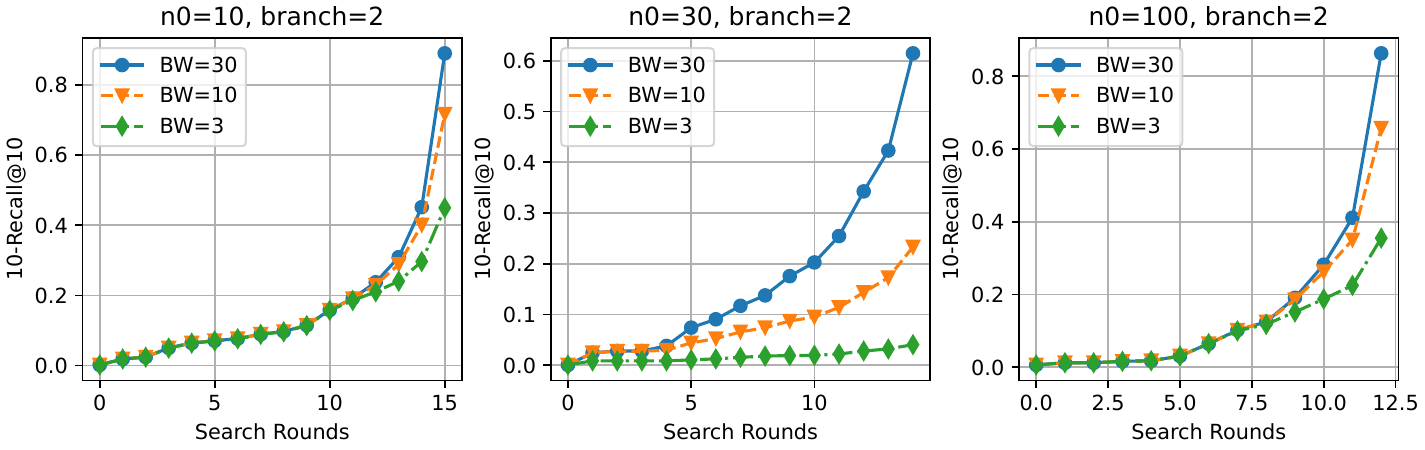}%
\caption{Recall vs. Search Rounds on UKBench dataset.}%
\label{fig:progress-ukbench}%
\end{figure}
\section{Experiments on Cifar60K}
\label{sec:expt-cifar60k}
\begin{figure}[ht]
\centering%
\includegraphics[width=0.98\textwidth]{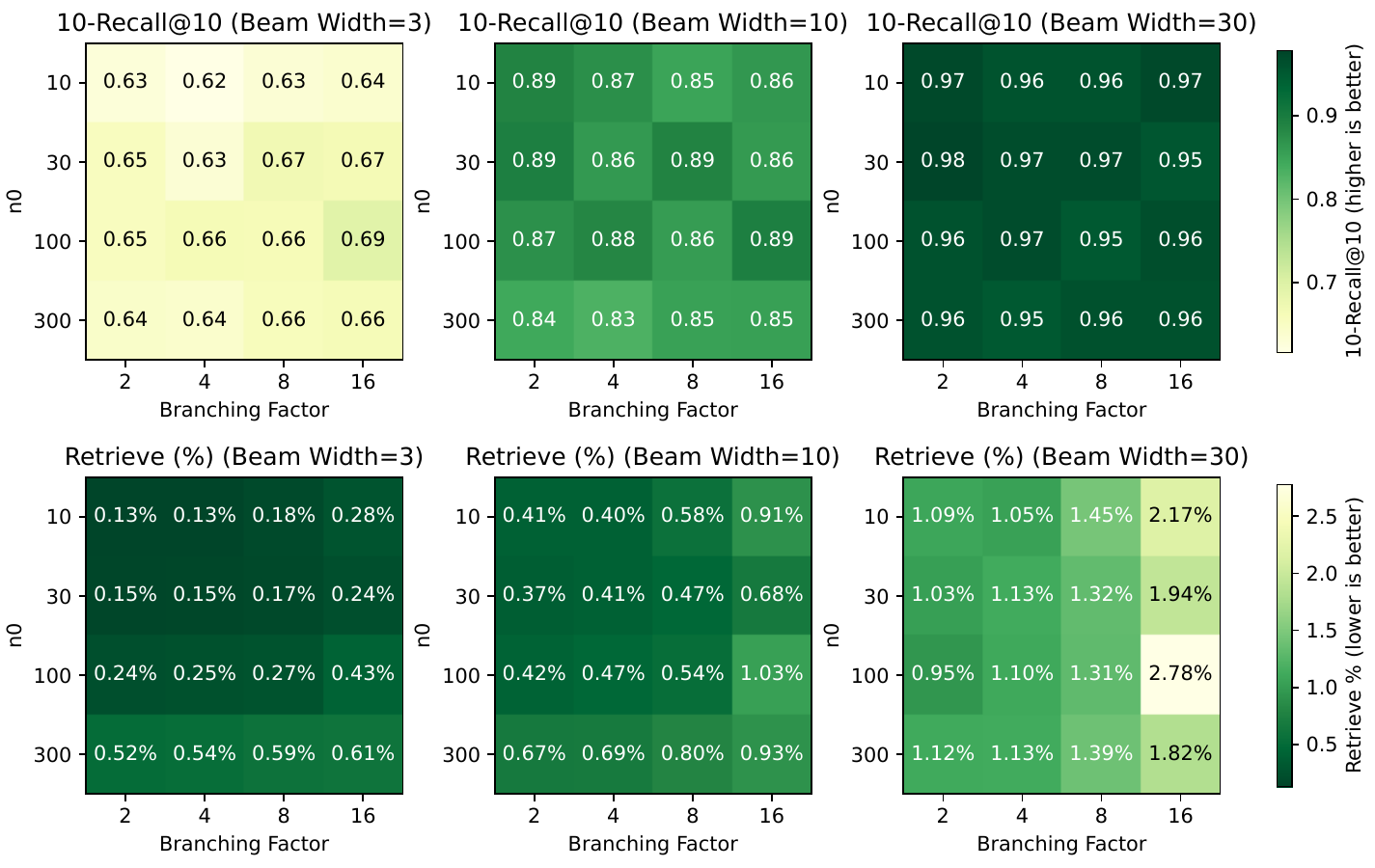}%
\caption{Heatmap of recall and retrieval amount on Cifar60K dataset.}%
\label{fig:heatmap-cifar60k}%
\end{figure}
\begin{figure}[ht]
\centering%
\includegraphics[width=\textwidth]{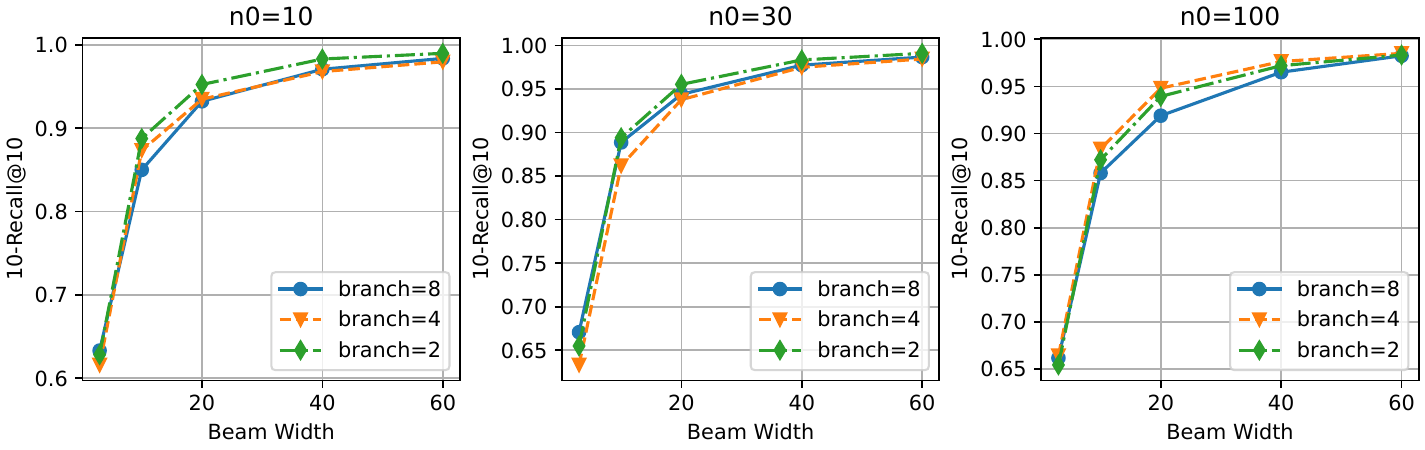}%
\caption{Recall vs. Beam Width on Cifar60K dataset.}%
\label{fig:beamwidth-cifar60k}%
\end{figure}
\begin{figure}[ht]
\centering%
\includegraphics[width=\textwidth]{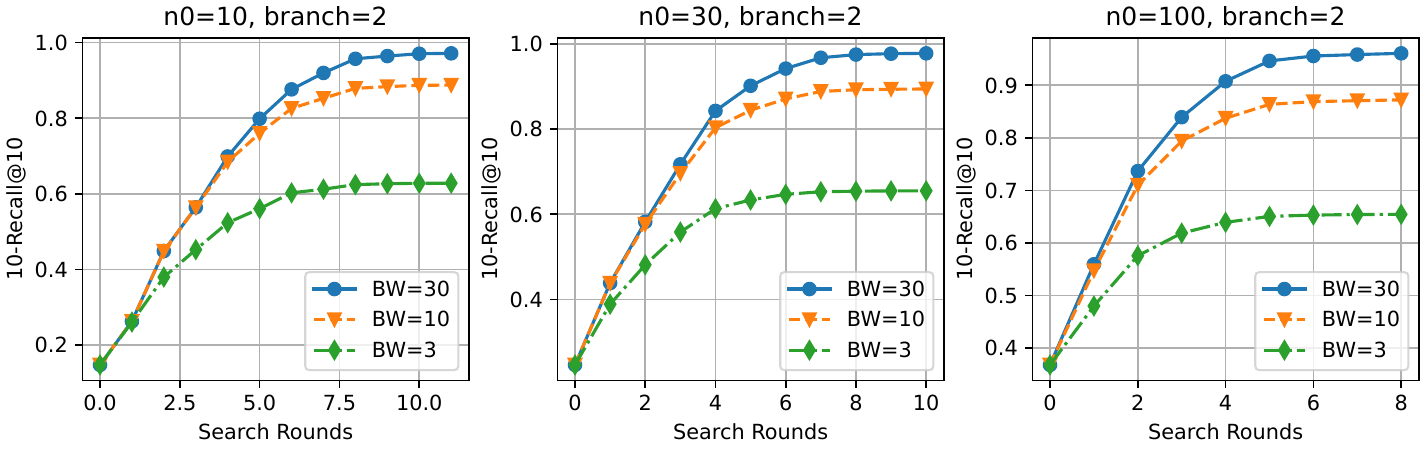}%
\caption{Recall vs. Search Rounds on Cifar60K dataset.}%
\label{fig:progress-cifar60k}%
\end{figure}
\begin{figure}[ht]
\centering%
\includegraphics[width=\textwidth]{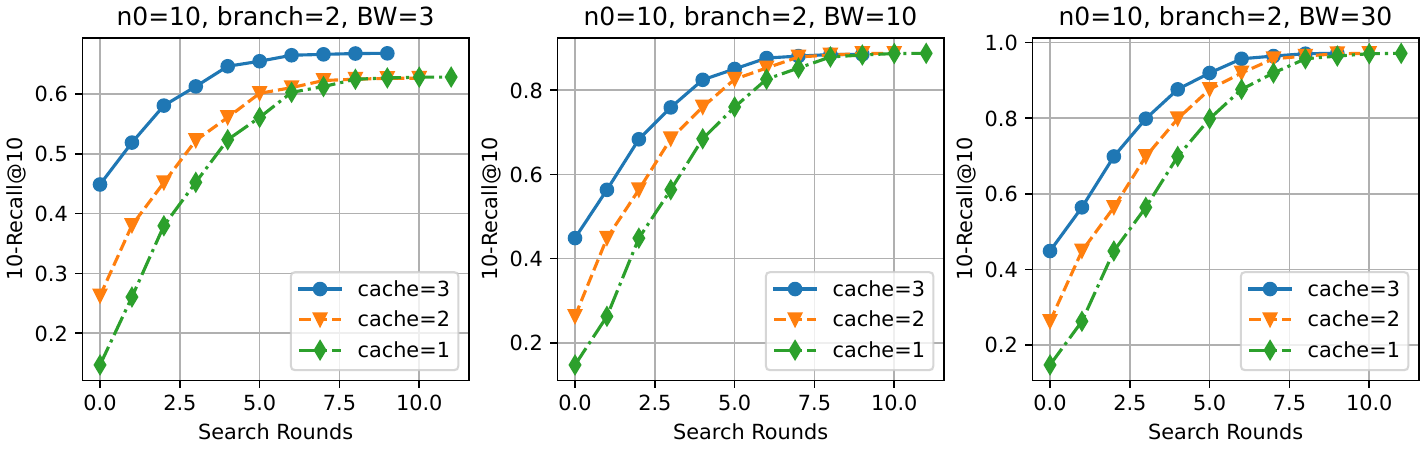}%
\caption{Effect of Cached Depth on Cifar60K dataset.}%
\label{fig:cache-cifar60k}%
\end{figure}
\clearpage
\section{Experiments on Yahoomusic}
\label{sec:expt-yahoomusic}
\begin{figure}[ht]
\centering%
\includegraphics[width=0.98\textwidth]{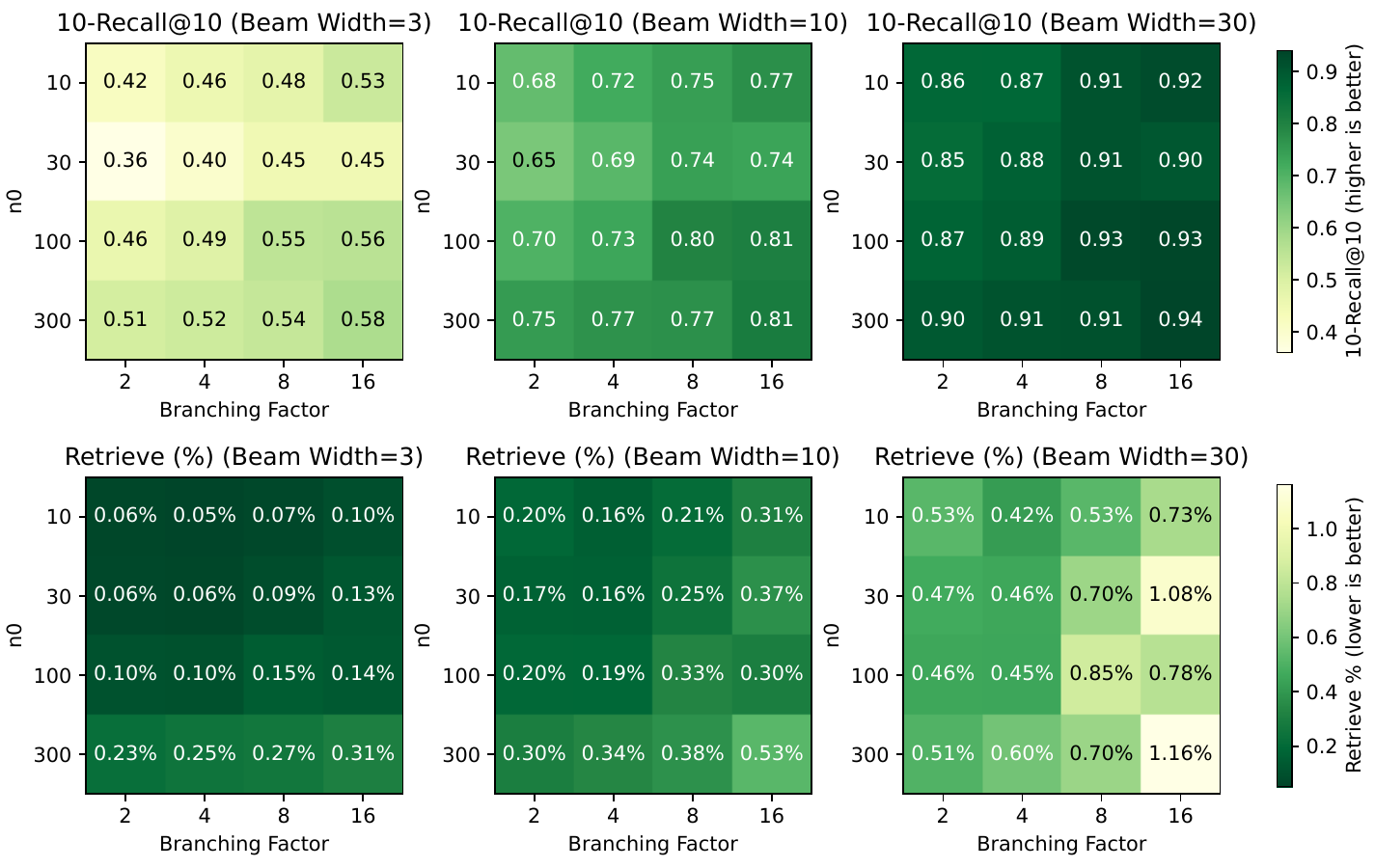}%
\caption{Heatmap of recall and retrieval amount on Yahoomusic dataset.}%
\label{fig:heatmap-yahoomusic}%
\end{figure}
\begin{figure}[ht]
\centering%
\includegraphics[width=\textwidth]{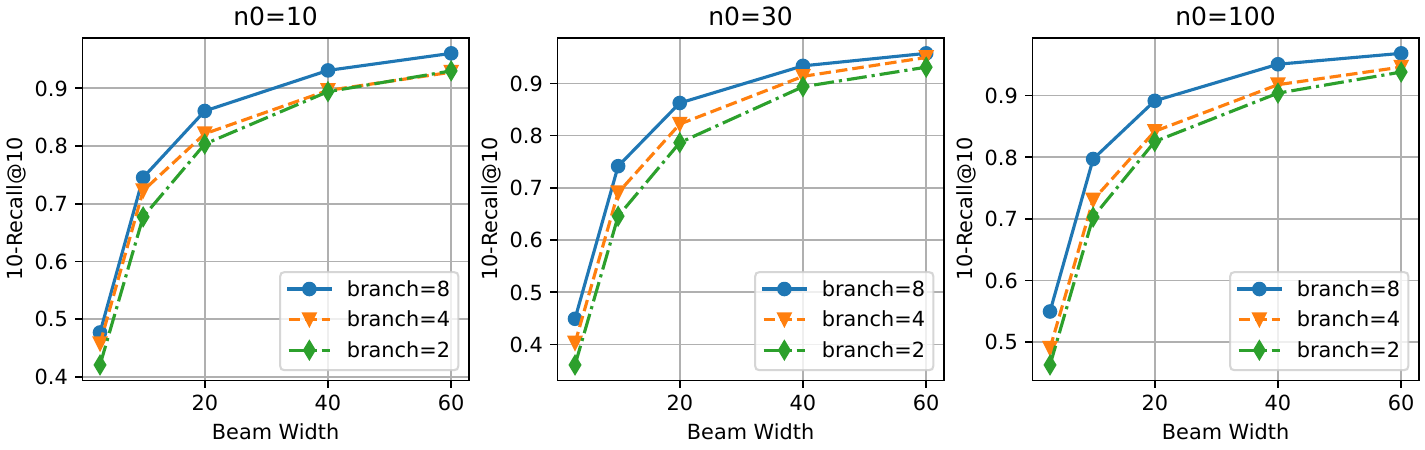}%
\caption{Recall vs. Beam Width on Yahoomusic dataset.}%
\label{fig:beamwidth-yahoomusic}%
\end{figure}
\begin{figure}[ht]
\centering%
\includegraphics[width=\textwidth]{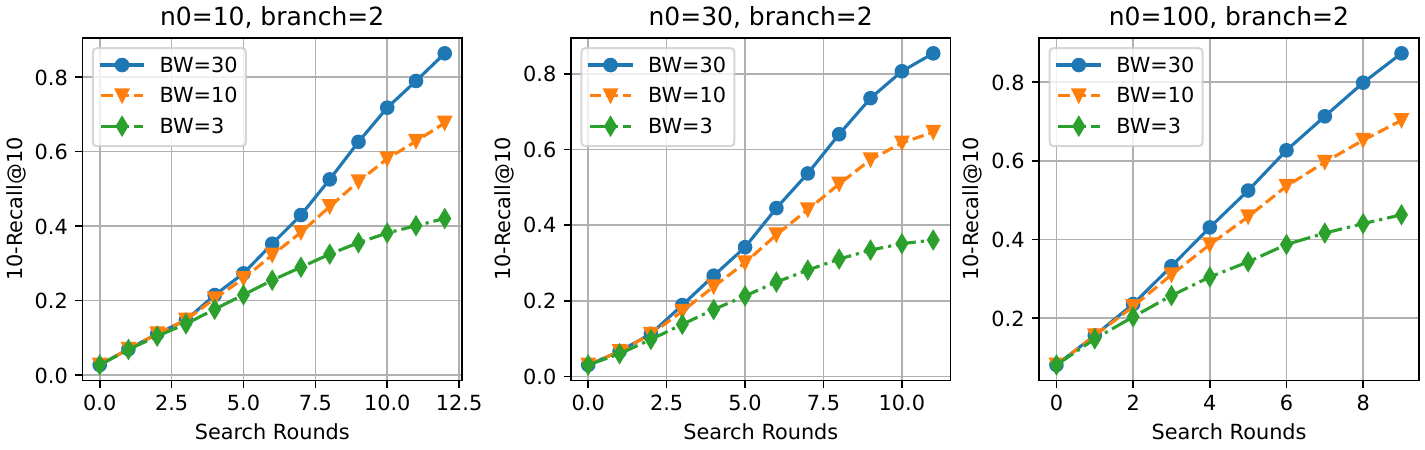}%
\caption{Recall vs. Search Rounds on Yahoomusic dataset.}%
\label{fig:progress-yahoomusic}%
\end{figure}
\begin{figure}[ht]
\centering%
\includegraphics[width=\textwidth]{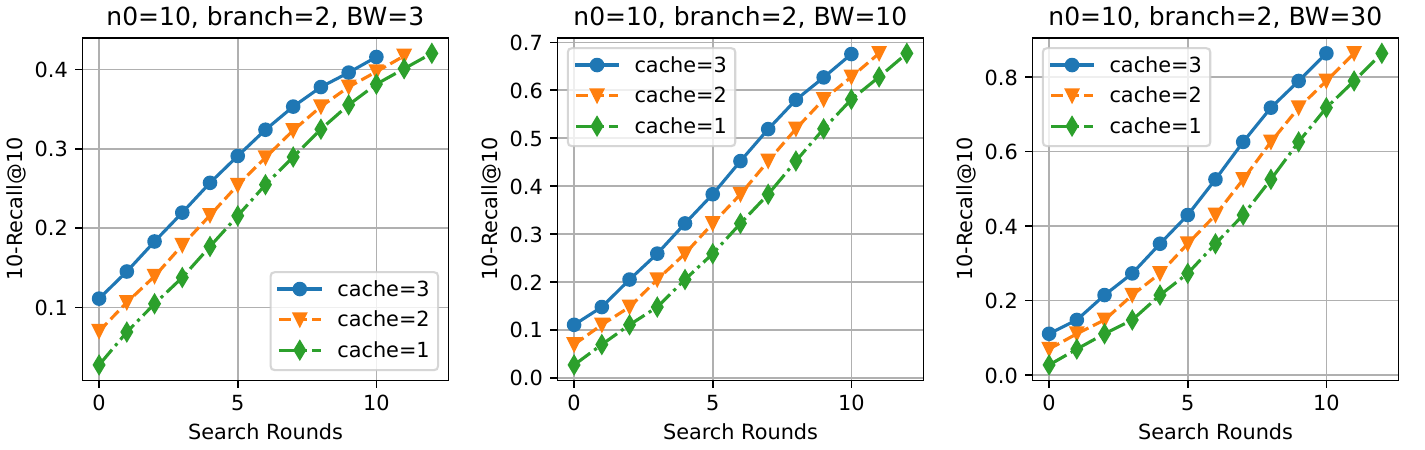}%
\caption{Effect of Cached Depth on Yahoomusic dataset.}%
\label{fig:cache-yahoomusic}%
\end{figure}